# ON TUNNELING OF ELECTRONS BETWEEN TWO CONDUCTING COPLANAR HALF-PLANES

*M. V. Davidovich*
Saratov National Research State University
41012, Saratov, Russia
davidovichmv@yandex.ru

The potential distribution acting on an electron moving between the two edges of a cut flat conductive sheet and a similar sheet with a cut, located on a dielectric substrate, has been obtained for different voltages applied to the edges. The potential was used to calculate the tunnel current in the case of a 2DEG in the form of conductive sheets. A metal film of nanoscale thickness on a dielectric substrate was considered. The results can be used to model a graphene transistor.

## 1. INTRUDUCTION

Recently, interest has grown in the study and application of two-dimensional structures in quantum electronics and optics, in particular, in tunneling in graphene [1–5]. When creating tunnel diodes and transistors based on two-dimensional structures such as graphene, borophene, as well as those involving a two-dimensional electron gas (2DEG) and similar materials, it is important to calculate the potential barrier, its transmission coefficient, and the tunneling current [6–8]. Hereinafter, by the word “barrier” in a generalized sense, we will understand the profile of the quantum potential $V(x)$, and in a narrow sense – a spike or a hump of such a profile. Typically, for problems of quantum transport in such mesoscopic structures, the density functional theory (DFT) method is used in the strong-coupling approximation, employing an approach based on nonequilibrium Green–Keldysh functions [9–12]. This approach works well for tunneling in structures of the 2DEG type in the case of narrow gaps of the order of atomic distances. For graphene, in particular, it allows one to determine differences in the tunneling current when the edges of the cut edge are defined as “armchair” or “zigzag” [9]. The approach requires introducing a model interaction into the system’s Hamiltonian [9], which decreases with an increase in the width of the cut (gap). In the case of graphene, the electrons located in the gap region are described by the same Hamiltonian as in graphene. Such a gap must be significantly smaller than 1 nm [9]. Obviously, when the gap is on the order of several nanometers, the electron in it can be considered free, and the approach described above loses accuracy. Therefore, it is of interest to describe the tunneling process within the framework of free electrons in the gap region, i.e., in the same way as is usually done when tunneling from metallic structures. In this work, a model problem concerning a 2DEG layer is used for this purpose, and an integral equation (IE) is formulated. The model problem is solved to determine the barrier profile. Its solution is then used to determine the tunneling current in structures with a 2DEG in the form of a metal film and graphene. Based on the solution of the IE, the potential profile in the gap is determined. Next, using the effective mass approximation in the Brillouin zone of graphene, the tunneling problem is solved based on the solution of the Schrödinger equation (SE), after which the tunneling current is calculated taking into account the density of states of quasiparticles in graphene. The approach is also used for thin, highly conductive metallic films on a dielectric substrate with a dielectric permittivity (DP) $\varepsilon$, described by the 2DEG model in the case where their thickness is significantly smaller than the gaps under consideration (for example, with thicknesses on the order of several nanometers and gap and gate widths on the order of several tens of nanometers). It should be noted that the substrate has a significant impact on the result, which is taken into account in the Green’s function (GF) used. In tunnel transistor designs based on graphene, both the placement of the gate on the substrate above the graphene sheet and the creation of a barrier using a dielectric [13–16], as well as the planar arrangement of electrodes [1–5, 17], are used. For planar designs, the work [17] uses a software package based on the TPF method to study the barrier obtained for various edges of the cut. It is shown that there is a strong dependence of the potential and the work function on whether the edge is formed in the “armchair” or “zigzag” pattern, as well as on the edge doping. Similar results were also obtained in [18] using the tight-binding method, where the presence of edge states of the “zigzag” type was established. It should be noted that there are two directions in the development of tunnel diodes and transistors: creating circuits with fast switching [14–16], as well as circuits with negative differential resistance (negative slope of the I–V curve) for amplification and generation of radiation in the THz range. We note that the output performance is highly dependent on the substrate or the absence thereof. The band structure also depends on the substrate [14, 19]. In this work, we do not consider edge effects associated with the type of atomic edge, treating it as smooth. All such effects can be taken into account by introducing the work function into the potential profile dependence when calculating the tunneling current [20].

An increase in tunneling current by several orders of magnitude can be achieved through resonant tunneling (RT). In this case, two-barrier and multi-barrier structures are of interest [6–8,21]. For them, it is important to have metastable levels in the potential well (or wells) between the barriers. For planar structures, configurations with several gate (grid) electrodes separated by gaps are of interest. It is convenient to apply the same gate voltage to such electrodes and make the structure quasi-periodic. If the gate potential is on the order of or greater than the drain (anode) potential, a multi-well quantum potential arises, with the same level of wells separated by barriers, in which the levels can group into bands. Such structures are promising for the development of high-current THz devices.

## 2. DISTRIBUTION OF THE QUANTUM POTENTIAL IN THE CUT

Let us consider a vacuum gap (cut) $-s < x < s$ cut into a conducting sheet. The sheet itself is considered as a 2DЭГ, but we introduce its finite thickness $t$. In such a gap, we will consider the electron to be free, but moving under the influence of the potential from the charges induced on the edges. The electron obeys the Schrödinger equation with a quantum potential $V(x)$. On the conducting edges, the electron may obey other equations. For example, for graphene, this could be the Dirac equation. For a metallic or semiconductor layer of a 2DEG, the electron can be considered free, but moving in a two-dimensional medium. Our first task is to find the potential distribution. Since tunneling is considered as a process with a static potential, it is quite possible to use the model of perfectly conducting half-planes. Accordingly, we have two conducting half-planes at $z=0$ in a vacuum, having a gap in the region $-s < x < s$, $-\infty < y < \infty$. Let a point charge $q$ be located in it at the point $(x_0, y_0, z_0)$. Its electrostatic potential is given by the Green’s function in the form $q\Phi_0(x, y, z, x_0, y_0, z_0) = q/(4\pi\varepsilon_0 R)$, which we represent as the integral [22]

$$\frac{1}{4\pi\varepsilon_0 R} = \int_{-\infty}^{\infty}\int_{-\infty}^{\infty} \frac{\exp\left(-ik_x(x-x_0) - ik_y(y-y_0) - \kappa(\mathbf{k})|z-z_0|\right)}{8\pi^2\varepsilon_0\sqrt{k_x^2+k_y^2}} dk_x dk_y, \tag{1}$$

where $R = \sqrt{(x-x_0)^2 + (y-y_0)^2 + (z-z_0)^2}$, $\kappa(k_x, k_y) = \sqrt{k_x^2+k_y^2}$. Expression (1) has a complex form, but due to the evenness with respect to the spectral quantities, it is real:

$$\frac{1}{4\pi\varepsilon_0 R} = \int_0^{\infty}\int_0^{\infty} \frac{\cos\left(k_x(x-x_0)\right)\cos\left(k_y(y-y_0)\right)\exp\left(-\sqrt{k_x^2+k_y^2}|z-z_0|\right)}{2\pi^2\varepsilon_0\sqrt{k_x^2+k_y^2}} dk_x dk_y.$$

For the charge in the plane of the gap, we should take $z_0 = 0$. Let us assume $y_0 = 0$, i.e., we take the $x$-axis passing through the charge. The charge in the gap near both edges excites a surface charge density $\sigma_{\pm}(x, y)$, which creates a potential $\Phi_q(x, y, z)$.Here $\sigma_{\pm}(x, y) = 0$ for $|x| < s$. Both the charge density and the potential are proportional to $q$. Similarly, the potential $U_a$ on the right edge (on the anode or drain) relative to the left edge (the cathode or source) excites a charge densities $\pm\sigma_0(x)$ on both edges, with $\sigma_0(x) = -\sigma_0(-x)$, and with $\sigma_0(x) = 0$ at $|x| < s$. Let us denote this potential as $\tilde{\Phi}(x,z)$. It does not depend on $y$. If there is no charge, and in the center $\tilde{\Phi}(0,y,z) = 0$, then on the left bank we must have $\tilde{\Phi}(x,0) = -U_a/2$, $x \le -s$, and on the right bank $\tilde{\Phi}(x,0) = U_a/2$, $x \ge s$. These two equations reduce to one and allow us to determine $\sigma_0(x)$. The total potential in the presence of a charge is now equal to

$$\Phi(x,y,z) = q\Phi_0(x,y,z,x_0,0,0) + \Phi_q(x,y,z) + \tilde{\Phi}(x,z) + U_a/2.$$

It contains a singular part $q\Phi_0$, and the regular part $\overline{\Phi}(x,y,z) = \Phi(x,y,z) - q/(4\pi\varepsilon_0 R)$ is equal to

$$\begin{aligned}
\overline{\Phi}(x,y,z) = & \int_{-\infty}^{-s} dx' \int_{-\infty}^{\infty} dy' \int_{-\infty}^{\infty}\int_{-\infty}^{\infty} \frac{\exp\left(-ik_x(x-x') - ik_y(y-y') - \kappa|z|\right)}{8\pi^2\varepsilon_0\kappa(k_x,k_y)} \left[\sigma_0(x') + \sigma_-(x',y')\right] dk_x dk_y + \\
& + \int_{s}^{\infty} dx' \int_{-\infty}^{\infty} dy' \int_{-\infty}^{\infty}\int_{-\infty}^{\infty} \frac{\exp\left(-ik_x(x-x') - ik_y y - \kappa|z|\right)}{8\pi^2\varepsilon_0\kappa(k_x,k_y)} \left[\sigma_0(x') + \sigma_+(x',y')\right] dk_x dk_y
\end{aligned}. \tag{2}$$

Setting z=0 in (2), we obtain an integral equation (IE) $\Phi(x,y,0) = 0$ in the region on the left bank of the cut (gap) and on the right bank of the cut $\Phi(x,y,0) = U_a$. On the left bank $q\Phi_0(x,0,0,x_0,0,0) + \Phi_q(x,y,0) = 0$, $x \le -s$.. Similarly, on the right bank of the cut, we have $q\Phi_0(x,0,0,x_0,0,0) + \Phi_q(x,y,0) = 0$, $x \ge> s$. By determining the functions $\sigma_\pm$ on both banks from these two equations, we find the potential distribution from (2).

We will adhere to the following concept. We determine the profile $V(x)$ of the emerging barrier along the line $-s < x < s$. We assume that the movement of electrons occurs in the plane $z=0$, i.e., we consider the solution to the one-dimensional Schrödinger equation (SE). Considering the conducting sheets as a 2DЭГ, in which the electrons have only the velocity components $v_x$ and $v_y$, we determine the density of electrons impinging on the potential barrier in the velocity interval $v_x$ and $v_x + dv_x$ or in a certain energy interval [23]. Some of them tunnel to the other side. Therefore, in fact, it is necessary to determine the transmission coefficient $D^+(\mathrm{E})$ of the barrier with the profile $V(x)$. To do this, we solve the Schrödinger equation (SE) and determine the barrier transmission. Then we calculate the linear current density $J^+$ from the left bank to the right bank by integrating, taking into account the electron energy distribution. We also need to calculate the current density $J^-$ in the reverse direction, from right to left. The total linear current density is then the difference between them $J = J^+ - J^-$. In all the results presented below $J \approx J^+$, since $J^-$ is exponentially small. For the number of electrons per second incident on a unit surface of a flat cathode with kinetic energy $E = p_x^2/(2m_e) = m_e v_x^2/2$, the following expression is known

$$dn_E^+ = \frac{m_e k_B T^+}{2\pi^2\hbar^3} \ln\left(1 + \exp\left(\frac{\mu_c - E}{k_B T^+}\right)\right) dE. \tag{3}$$

In it, the chemical potential of the cathode $\mu_c = E_{Fc}$ is equal to its Fermi energy (FE), $T^+ = T_c$ is the temperature of the cathode, $m_e$ is the electron mass, and expression (3) is obtained by averaging over all energies of transverse motion. For a real metallic 2DEG of thickness $t$, the motion along the $z$-axis occurs as multiple reflections from the boundaries with the same velocities, i.e., their formal accounting is the same as integrating over velocities with infinite limits. Due to the way it is obtained, the energy in (3) is not limited, but in reality, when solving the Schrödinger equation, $E << m_e c^2$. When calculating temperature dependencies, it is sufficient to take the upper limit for $E$ on the order of 2–3 FE. From (3), for cold emission $T_c \to 0$, we obtain $T_c \to 0$. Obviously, in the case of a 2DEG with thickness $t$, for the number of electrons per unit length, one should take $d\tilde{n}_E^+ = t\pi^{-2}\hbar^{-3}(m_e/2)(\mu_c - E)dE$ and a similar value for (3). A true 2DEG of the type found in graphene, borophene, and other two-dimensional materials requires obtaining the specified dependencies on the momentum $p_x = k_x\hbar$ by averaging over the Brillouin zone in terms of the magnitude $p_y = k_y\hbar$. Thus, in the region $-s < x < s$, one should solve the Schrödinger equation.

$$\left(-\frac{(\hbar\partial_x)^2}{2m_e} + V(x)\right)\psi(x, E) = 0. \tag{4}$$

We determine the quantum potential $V(x)$. It is equal, up to a constant, to the work required to move an electron from the left bank to point $x$. We will choose the specified constant so that the potential on the left bank is equal to the work function (WF) from the cathode, with a minus sign $V(-s) = -W_c$. Further, for generality, we denote all quantities related to the cathode by the symbol “$c$” and those related to the anode by the symbol “$a$”, although in the numerical analysis we will take their materials to be the same. Thus,

$$V(x) = -W_c + \int\limits_{-s+\delta}^{x} F(x')dx'. \tag{5}$$

The lower limit in (5) is taken as the value $-s + \delta$, where $\delta$ is a small size on the order of the ion radius or half the period of the crystal lattice. Formally, at $x = -s$, i.e., at zero distance from the charge to the edge, according to (2), the force is infinite, since a singularity occurs. Due to the real atomic structure, the force ceases to act at a distance $\delta$. Placing the electron $q = -e$ at point $x = -s + \delta$, we find from (2) the charge distribution, and then the potential at this point $\overline{\Phi}(-s+\delta,0,0)$ when the singular value $-e/(4\pi\varepsilon_0 R)$ is removed from (2). The magnitude $-e\overline{\Phi}(-s+\delta,0,0) = W_c$ determines the WF from the cathode. Indeed, if we consider an electron to the left of the conducting plane at point $x$, the problem can be solved using the method of images by placing a charge $+e$ at point $-x$. The force attracting the electron to the plane is $F = -e^2/(4\pi\varepsilon_0 d^2)$, $d = 2x$, and the work done to move it is $A(x) = W_c - e^2/(16\pi\varepsilon_0(x+\delta))$. To avoid an infinite force at zero (where the image force does not act) and infinite work, we move the electron from a point shifted by the magnitude $\delta$. When the electron is moved to infinity, we obtain the WF: $A(\infty) = W_c$. In this case at $x = 0$, we have $A(0) = 0$ and the definition of the introduced constant in terms of the WF: $W_c = e^2/(16\pi\varepsilon_0\delta)$. For an WF of 3.6 eV, we have $\delta = 0.1$ nm. Thus, we have found an integral relationship linking the WF with the parameter $\delta$.

To calculate (5), the force must be determined. Since an electron does not act on itself, for this purpose, in (2) one should set $q = -e$, solve the IE, omit the term $\Phi_0$, and determine the force as $F(x) = -eE_x = e\left\lfloor \partial_x \Phi_{-e}(x,0,0) + \partial_x \tilde{\Phi}(x,0) \right\rfloor$. At the same time, for each $x$, it is necessary to solve the IE with the specified term $\Phi_0$, which leads to the proportionality to the density $\sigma_{\pm}(x,y)$ and to the quantity of charge $-e$. By integrating expression (5), we obtain $V(x) = -W_c + e\Phi_{-e}(x,0,0) + e\tilde{\Phi}(x,0)$.

## 3. APPROXIMATE DEFINITION OF THE QUANTUM POTENTIAL

The methods of tight banding model and density functional theory give an ionization potential of about 4.5–4.7 eV for graphene sheets of finite size. As the size increases, it reaches saturation, so the average work output from a graphene sheet can be considered equal to $W$ =4.7 eV. For a 2DEG layer of several atomic layers, it is quite possible to consider the WF both perpendicular and longitudinal along the $x$ direction to be equal to the WF from a massive sample. For most metals, this WF is of the order of 4–5 eV. Let us consider an approximate definition of $V$. Let us define it for $\tilde{\Phi}(x,0)$ at $x > s$:

$$\tilde{\Phi}(x,0)=\int\limits_s^\infty dx'\int\limits_0^\infty \frac{\sin(k_x x)\sin(k_x x')}{\pi\varepsilon_0 k_x}\sigma_0(x')dk_x = U_a/2. \tag{6}$$

Equation (6) can be easily solved numerically with the definition $\sigma_0$, but it is highly desirable to obtain its approximate solution. To do this, we will use an approximation $\sigma_0(x)=\sigma_0(s)\exp(-\alpha(x-s))$. By calculating the integral with respect to the coordinate

$$I(k_x)=\int\limits_s^\infty \sin(k_x x)\sigma_0(s)\exp(-\alpha(x-s))dx,$$

we have the result

$$I(k_x)=\frac{k_x\sigma_0(s)}{\alpha^2+k_x^2}\left(\frac{\alpha\sin(k_x s)}{k_x}+\cos(k_x s)\right).$$

Now, multiplying (6) by $\sigma_0(x)$ and integrating, we obtain

$$\sigma_0(s)=\frac{\pi\varepsilon_0 U_a}{2\alpha\int\limits_0^\infty\left(\frac{\alpha\sin(k_x s)}{k_x}+\cos(k_x s)\right)^2\frac{k_x dk_x}{\left(\alpha^2+k_x^2\right)^2}}.$$

This equation determines the charge density approximately on average. Let’s calculate the integral in the denominator. It breaks down into integrals that can be found in a reference book (see [24], formulas 2.5.9). Exactly,

$$I_1=\alpha^2\int\limits_0^\infty\frac{\sin^2(k_x s)}{k_x\left(\alpha^2+k_x^2\right)^2}dk_x=\frac{s}{8\alpha}\left\{\exp(s\alpha)\mathrm{Ei}(-s\alpha)-\exp(-s\alpha)\mathrm{Ei}(s\alpha)\right\},$$

$$I_2=\alpha\int\limits_0^\infty\frac{\sin(2sk_x)}{\left(\alpha^2+k_x^2\right)^2}dk_x=\frac{\pi}{4\alpha^2}(2s\alpha+1)\exp(-2\alpha s),$$

$$I_3=\int\limits_0^\infty\frac{k_x dk_x}{2\left(\alpha^2+x^2\right)^2}dk_x=\frac{1}{4\alpha^2},$$

$$I_4=\int\limits_0^\infty\frac{\cos(2sk_x)}{2\left(\alpha^2+k_x^2\right)^2}k_x dk_x=\frac{1}{8\alpha}\left\{\frac{2}{\alpha}+s\left[\exp(s\alpha)\mathrm{Ei}(-s\alpha)-\exp(-s\alpha)\mathrm{Ei}(s\alpha)\right]\right\}.$$

Here, Ei is the integral exponential. Finally, we obtain the result

$$\sigma_0(s)=\frac{\pi\varepsilon_0 U_a}{2\alpha(I_1+I_2+I_3+I_4)}. \tag{7}$$

Now we need to determine the parameter $\alpha$. We will find it from the condition

$$\tilde{\Phi}(s,0)=\int_0^\infty I(k_x)\frac{\sin(k_x s)}{\pi\varepsilon_0 k_x}dk_x=\frac{U_a}{2}, \tag{8}$$

$$\sigma_0(s)\int_0^\infty \frac{1}{\alpha^2+k_x^2}\left(\frac{\alpha\sin^2(k_x s)}{k_x}+\frac{\sin(2k_x s)}{2}\right)dk_x=\frac{U_a}{2}\pi\varepsilon_0. \tag{9}$$

Calculating the integral in (8), we have $I_5+I_6=\alpha(I_1+I_2+I_3+I_4)$, where the integrals are denoted

$$I_5=\alpha\int_0^\infty \frac{\sin^2(k_x s)}{(\alpha^2+k_x^2)k_x}dk_x=\frac{1}{4\alpha}\{2[C+\ln(s\alpha)]-[\exp(-s\alpha)\mathrm{Ei}(s\alpha)+\exp(s\alpha)\mathrm{Ei}(-s\alpha)]\},$$

$$I_6=\int_0^\infty \frac{\sin(2k_x s)}{2(\alpha^2+k_x^2)}dk_x=\frac{1}{8\alpha}\{\exp(s\alpha)\mathrm{Ei}(-s\alpha)-\exp(-s\alpha)\mathrm{Ei}(s\alpha)\}.$$

The value $\alpha$ is determined from the transcendental equation $\alpha=(I_5+I_6)/(I_1+I_2+I_3+I_4)$. It is found iteratively. Substituting as the zero approximation $\alpha=1/s$, we find in the first approximation $\alpha=0.208/s$. Further iterations have almost no effect on the result. We found the integral by differentiating formula 2.5.9.15 from [24] with respect to the parameter $\alpha$ (using the notation of this work). The integral was found by differentiating formula 2.5.9.12 from [24] (or the integral). by the $s$ parameter.

To determine (5), we need to find the function $\Phi_q(x,y,z)$. Let’s consider the Fourier transform with respect to the variable $y$:

$$\sigma_\pm(x,y)=\frac{1}{2\pi}\int_{-\infty}^{\infty}\exp(-ik_y y)\sigma_\pm(x,k_y)dk_y,\quad \sigma_\pm(x,k_x)=\int_{-\infty}^{\infty}\exp(ik_x y)\sigma_\pm(x,y)dy.$$

Let the electron move along the line $y=0$, $z=0$. Since the functions $\sigma_\pm(x,y)$ are even with respect to $y$, these functions are even with respect to $k_y$. Now it is necessary to find the solution to the equation $\Phi_0(x,0,0,x_0,0,0)+\Phi_q(x,y,0)=0$, where $\Phi_0(x,0,0,x_0,0,0)=(4\pi\varepsilon_0|x-x_0|)^{-1}$. Because

$$\Phi_0(x,0,0,x_0,0,0)=\int_{-\infty}^{\infty}\int_{-\infty}^{\infty}\frac{\exp(-ik_x(x-x_0))}{8\pi^2\varepsilon_0\sqrt{k_x^2+k_y^2}}dk_x dk_y=\int_0^\infty\int_0^{\pi/2}\frac{\cos(\kappa\cos(\varphi)(x-x_0))}{2\pi^2\varepsilon_0}d\varphi d\kappa, \tag{10}$$

let us calculate the integral over the angle using the formula for expanding the cosine in terms of Bessel functions. As a result, we have

$$4\pi\varepsilon_0\Phi_0(x,0,0)=\int_0^\infty J_0(\kappa(x-x_0))d\kappa=|x-x_0|^{-1}. \tag{11}$$

Thus, the integral representation (10) yields the same result as that obtained from the representation of the GF in the usual form via the distance $R$ between the source point and the observation point. The integral $\Phi_q(x,y,0)$ with respect to the coordinate $x$ is transformed over an infinite region by subtracting the integral over the region $|x| \leq s$. Obviously, with a strict approach, one should solve the integral equation with the integration region $L$ along the $x$-axis, consisting of two regions $(-l,-s)$ and $(l,\infty)$, and for $|y| < d$ along the $y$-axis:

$$\frac{-q}{\sqrt{(x-x_0)^2+y^2}} = \int_0^\infty dy' \int_L \left[ \frac{1}{\sqrt{(x-x')^2+(y-y')^2}} + \frac{1}{\sqrt{(x-x')^2+(y+y')^2}} \right] \sigma(x',y')dx'. \qquad (12)$$

Hereи $|x| > s$.

If the density $\sigma_0(x)$ is determined approximately analytically, it is also convenient to find the function $\sigma(x,y)$. To do this, consider the charge near the edge of the conducting plane at a distance $x_0$. For the same case of charge near the plane $x=-s$, we have a surface charge density $\tilde{\sigma}(x,y,z) = -q(x-x_0)(x_0^2+y^2+z^2)^{-3/2}/\pi$. It is convenient to take an approximation of the charge density in (12) in the form $\sigma(x,y) = -qx_0 f(x)(x_0^2+y^2)^{-3/2}/\pi$. The function $f(x)$ can be found from a one-dimensional integral equation obtained by multiplying (12) by $-\sqrt{(x-x_0)^2+y^2}/q$ and integrating over $y$. This function should have an approximate form $f(x) = a\exp(-\alpha(x-s))$ when $x > s$ and $f(x) = b\exp(\alpha(x+s))$ when $x < -s$. By integrating (12) with respect to $x'$, we obtain a function that should be approximately equal to one on the edges of the cut. By imposing this condition at $x = \pm s$, we find two linear equations to determine $a$ and $b$. With this approximation, these parameters depend on the location of the charge at $x_0$. This approximation works well when the gap is sufficiently large, when the mutual influence of the edges is weak.

We will obtain another approximate analytical solution to the problem of the charge in the gap between two banks of conducting half-planes. Let us consider the charge between the perfectly conducting plates of a flat capacitor formed by the planes $x = \pm s$. The exact solution to the problem is given by a series of images [25,26]. In this case, a surface charge density is induced on the capacitor plates. It can be found explicitly. Since we will be using an approximation in what follows, and also because the series converges very quickly, we will take two terms in it: the image of the cathode $-q$ at point $x = -(2s+x_0)$ and the image of the anode $-q$ at point $x = (2s-x_0)$. The charges under consideration generate a field that is equivalent to the field generated by a charge $q$ at point $x_0$ and surface charges $\sigma_-(y,z) = -q(s+x_0)/\left(y^2+z^2+(s+x_0)^2\right)^{3/2}$, $\sigma_+(y,z) = -q(s-x_0)/\left(y^2+z^2+(s-x_0)^2\right)^{3/2}$. Indeed, by defining the potential in the form

$$4\pi\varepsilon_0\Phi(x,y,z) = \frac{q}{\sqrt{(x-x_0)^2+y^2+z^2}} + \frac{-q}{\sqrt{(x+2s+x_0)^2+y^2+z^2}} + \frac{-q}{\sqrt{(x-2s+x_0)^2+y^2+z^2}}$$

and by determining the charge density $\sigma_\pm(\pm s,y,z) = \mp\varepsilon_0 E_x(\pm s,y,z) = \pm\varepsilon_0\partial_x\Phi(x,y,z)_{x=\pm s}$, we will find

$$\sigma_+(y,z) = -\frac{q}{4\pi}\left[\frac{2(s-x_0)}{\sqrt{(s-x_0)^2+y^2+z^2}^{\,3}} - \frac{3s+x_0}{\sqrt{(3s+x_0)^2+y^2+z^2}^{\,3}}\right], \tag{13}$$

$$\sigma_-(y,z) = -\frac{q}{4\pi}\left[\frac{2(s+x_0)}{\sqrt{(s+x_0)^2+y^2+z^2}^{\,3}} - \frac{3s-x_0}{\sqrt{(3s-x_0)^2+y^2+z^2}^{\,3}}\right]. \tag{14}$$

The specified charge densities are such that all field lines from charge $q$ close on them, and there is no field outside the capacitor. Assuming, approximately, that the charge density distribution is preserved, bend the planes $x = \pm s$ along the $y$-axis so as to form two half-planes, respectively $x \geq s$, and $x \leq s$. We assume that the surface charge densities $\sigma^\pm(x,y)$ on the half-planes are described by twice the values (13) and (14), in which the substitution should be made $z^2 \to (s \mp x)^2$, i.e. $\sigma^\pm(x,y) = 2\sigma^\pm(y, s \mp x)$. Then we have

$$\sigma_\pm(x,y) = -\frac{q}{2\pi}\left(\frac{2(s\mp x_0)}{\sqrt{(s\mp x_0)^2+y^2+(x\mp s)^2}^{\,3}} - \frac{3s\pm x_0}{\sqrt{(3s+x_0)^2+y^2+(x\mp s)^2}^{\,3}}\right). \tag{15}$$

Densities $\sigma_\pm(x,y)$ make it possible to determine the potential. Near the edges, it leads to a singular electric field. Expression (15) is approximate, since at the bend the charges will start moving and their density will change. Therefore, the potential at the banks will not be strictly constant. However, the density (15) has the correct singularity at the edge and describes the field in the gap quite well. The singularity is related to the method of images and occurs even in the case of a flat cathode. In a structure with a plane, the distance from the electron to a point on $z$ on the plane $x = -s$ is $\sqrt{z^2+x_0^2}$. The distance from the electron to the corresponding point after the inflection is $z + x_0$. For points near the shore (z is small), their ratio is close to one. For distant points on the plane ($z$ is large), their ratio is also close to one. Since the field lines of a charge close to the shore close on distributed surface charges in both the first and second cases, we should expect that the obtained distribution (13) is close to the real one. A significant difference may be observed at the midpoints $z \approx x_0$, where the specified ratio is of the order of $\sqrt{2}$. However, the most significant contribution to the potential is provided by the distributed charges near the shore. Thus, we can expect distribution (15) to provide a fairly accurate description of the potential for a charge near the shore. As the distance from the shore increases, the potential changes only slightly (Fig. 1, curve 1). This conclusion is confirmed by a rigorous numerical calculation.

In real structures, the image force does not act on an electron at distances on the order of interatomic distances. For an electron, we should take $q = -e$. Let us denote such a distance as $\delta$ and reduce the solution domain by the value $2\delta$, i.e., we take $s' = s - \delta$. Earlier, we used the domain $-s \le x \le s$ in equation (2). However, due to the singularity, it should be taken in the form $-s' \le x \le s'$ and integrated from $-s'$. The domain $\delta$ is actually comparable to the gap typically used in the DFT method for modeling tunneling. Accordingly, in the region $|x| \le s'$, we consider the electron to be free (in the sense that it is no longer a quasiparticle), having the mass $m_e$ and described by the Schrödinger equation with the potential defined above.

Compared to plane-parallel diodes and triodes, the given potential profiles have slightly more sharply peaked barriers, which is manifested in the concavity of the rear slope of the barrier. This is due to the fact that as one moves away from the edge, the potential caused by the voltage at the anode changes more rapidly than when moving away from the plane. A significant reduction in the work function when the structure is placed on the substrate at high voltages can lead to the complete disappearance of the barrier (Fig. 1, dashed curve 8), i.e., the profiles $V(x)$ behave like slopes into a potential well.

## 4. NUMERICAL ALGORITHM FOR DETERMINING POTENTIAL

Equation (12) is quite complex, as it is defined in infinite domains. To solve it numerically, we replace the semi-infinite segments with large but finite segments $(-l, -s)$ and $(s, l)$, $l >> s$. For the other coordinate, we also consider a finite region $|y| \le D$, $D >> s$. We seek the solution using the Galerkin method by means of piecewise-constant approximation of the charge density in small rectangular regions. Then $\sigma_{\pm}$ is proportional to $q$. It is convenient to immediately impose a zero potential on the left bank and a potential $U_a$ on the right bank, i.e., to look for the total surface charge density $\sigma = \sigma_{\pm} + \sigma_0$ in (12). Once the surface charge density $\sigma$ is determined from (12), the potential in the gap is determined as the right-hand side of (12), and the potential function (5) is obtained by multiplying this electrostatic potential by the charge of the electron $-e$ and subtracting the result of the exit work W. In the numerical solution of the integral equation (12) with a two-dimensional piecewise constant approximation of $\sigma$, the two-dimensional integrals over $x'$ and $y'$ for the matrix elements are calculated explicitly in terms of elementary functions, and the problem reduces to solving a system of linear algebraic equations. The results for the approximate model (13)–(15) are presented in Fig. 1. The numerical model matches them with an accuracy of up to 10 % and have a slight jaggedness. The calculations were carried out with $L = D = 20s$. Similar results for a triode are presented in Fig. 2. In this case, we have three regions for specifying and determining the charge. Symmetry with respect to y was used in the solution, i.e., the problem was solved in half of the domain.

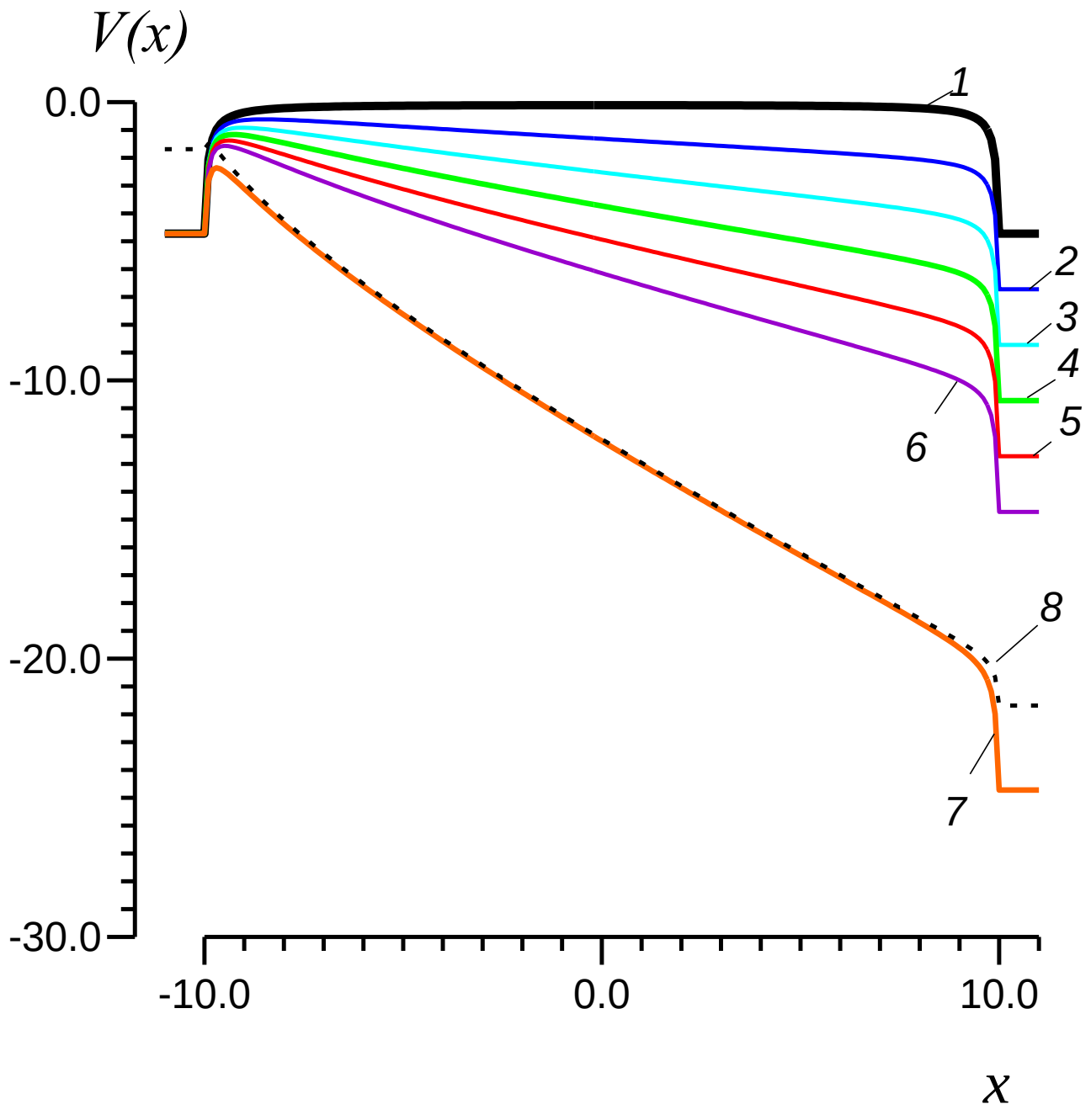

Fig. 1. Potential distribution (eV) depending on the coordinate $x$ (nm) in a diode at $W$=4.7 eV and various anode voltages (V): $U_a$=0 (curve 1); $U_a$ =2 (2); $U_a$ =4 (3); $U_a$ =6 (4); $U_a$ =8 (5); $U_a$ =10 (6); $U_a$ =20 (7). Curve 8 corresponds to curve 7 for $\varepsilon$=4.7, i.e., effective WF is 1 eV

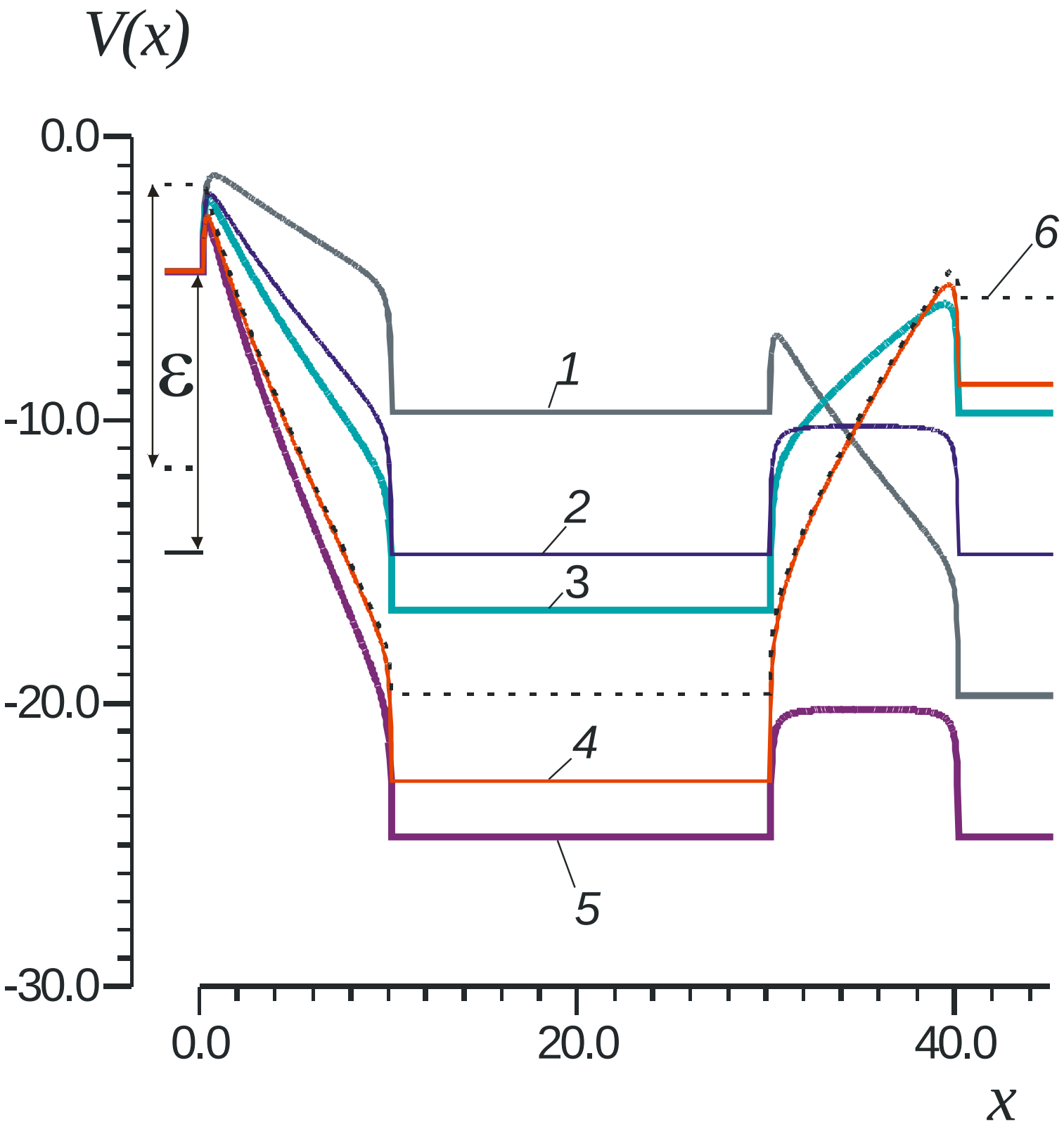

Fig. 2. Potential profile $V(x)$ (eV) as a function of the $x$ coordinate (nm) in the triode at $W$=4.7 eV, gap widths $2s1=2s2=10$ nm, gate width $t$=20 nm, and various gate $U_g$ and anode $U_a$ voltages (V): $U_g=5$, $U_a=15$ (curve 1); $U_g=10$, $U_a=10$ (2); $U_g=12$, $U_a=5$ (3); $U_g=18$, $U_a=4$ (4); $U_g=20$, $U_a=20$ (5). Curve 6 corresponds to curve 4 for DP $\varepsilon=4.6$

The method of constructing a potential profile under consideration is based on the assumption of the ideal conductivity of the sheet. This implies the presence of charge carriers in it, good conductivity, and the possibility of neglecting the internal field. Real thin metal films, with a thickness of several nm, can no longer be considered as two-dimensional conducting sheets when the gap values are of the order of their thickness. Tunneling leads to current, and since the film has finite conductivity, a tangential electric field arises on its surface, penetrating inward. At a length scale on the order of the mean free path (for metals ~ 30 nm), transport can be considered ballistic, and such a field accelerates the electrons approaching the edge. This is equivalent to a reduction in the work function.

## 5. APPROXIMATE ACCOUNTING OF THE SUBSTRATE

In reality, a thin film must be placed on a dielectric substrate. Then all the above results should be modified for this case, i.e., it is necessary to find the electrostatic Green’s function of a point charge above the substrate. In statics, such a Green’s function can be found using the method of images. Specifically, for a point charge $q$ at point $(x_0, y_0, z_0)$, a charge $q(1-\varepsilon)/(1+\varepsilon)$ must be added at point $(x_0, y_0, -z_0)$ [26]. This Green’s function describes the field when $z \geq 0$, which, when $z = 0$, simply reduces to the introduction of a multiplier $2/(1+\varepsilon)$. In a dielectric, the Green’s function is different, but we do not need it there. Thus, when moving along the interface with a thick substrate, images located at large distances can be neglected, leaving one main image. This leads to a decrease of the WF in $2/(1+\varepsilon)$ time. If the substrate has a thickness of $d$, GF is constructed using the method of multiple images [25–27]. For a charge near a plane $z = 0$ for a substrate $d > s$ that is not too thick, it is sufficient to take into account single images relative to the planes $z = 0$ and $z = -d$ (i.e., only two). Accordingly, this is the charge $q(1-\varepsilon)/(1+\varepsilon)$ at a point $z = 0$ and the charge $-q\varepsilon(1-\varepsilon)/(1+\varepsilon)^3$ at a point $z = -2d$ (see, for example, [26]). Actually, the second image provides the correction. Since DP $\varepsilon > 1$, the first image has a different sign compared to the original charge and reduces its field. The second image has the same sign, but its magnitude is significantly smaller, and it is located at a fairly large distance. For example, with a sufficiently large DP $\varepsilon = 9$, the first image is essentially $-0.8q$, and the second is $0.072q$. If the substrate is metallized at the bottom, the double series of images should be constructed relative to the dielectric and metallic boundaries [27]. The simplest approximate solution can be obtained by reflecting the effective charge $2q(1+\varepsilon)$ relative to the metallic plane $z = -d$, i.e., by taking the charge $-2q(1+\varepsilon)$ at point $z = -2d$ in a symmetrical manner. In this case, the two-dimensional GF $G(x, y \mid x', y')$ of the problem is determined by two functions of type (1):

$$G(x, y \mid x', y') = \left[ 2\Phi_0(x, y, 0, x', y', 0) + \varepsilon(\varepsilon - 1)\Phi_0(x, y, 0, x', y', -2d)/(1+\varepsilon)^2 \right]/(1+\varepsilon).$$

In Fig. 1, the case of a dielectric is represented by the dashed curve (8), and in Fig. 2, by the dashed curve (6). The presence of a dielectric sharpens (narrows) the barrier and reduces its height due to the elevation of the Fermi level. In the case of a potential well between two peaks, Fig. 2, the presence of a dielectric also reduces the depth of the well (dashed curve). When an electron moves along the boundary of the dielectric, an attractive force toward the surface arises due to images. In vacuum electronics, the beam-locking effect is known due to the deposition of electrons onto the surface of a dielectric. In this case, the electrons move ballistically under a constant potential along the slow-wave system. In our case, an electron flow tunnels, and beam locking does not occur: the electron deposited on the surface continues to move under the influence of the potential. The deposited electrons prevent further deposition.

# 6. WAVE FUNCTION IN GRAPHENE

Graphene is a truly two-dimensional conducting sheet. However, at zero temperature, it has no free charge carriers, and its conductivity is minimal and quantum-mechanical. At room temperature, some electrons may be in the valence band, and temperature-dependent conductivity arises. An increase in the carrier concentration can be achieved by doping, applying a perpendicular external field, or through optical pumping. In the latter case, non-equilibrium “negative” conductivity is possible [28]. Typically, quantum transport in graphene is analyzed near the Fermi level, since only there, at a low chemical potential and temperature, can electrons be present in the conduction band. However, electrons from the deep parts of the valence band can participate in tunneling. This is especially true for RT, when corresponding energy levels exist in the quantum well. Due to the curvature of the band, such electrons have a non-zero effective mass [29]. The very large mean free path in graphene, when a field is applied, can lead to ballistic transport, but this is characteristic of Dirac fermions. Near the Fermi level (Dirac points), the charge carriers in graphene are precisely Dirac fermions. Their incidence speed on a barrier can reach a value of $v_F = 10^6$ m/s, the effective mass is close to zero, however, the density of states has a zero minimum in the vicinity of the Fermi level, see Fig. 3. An external field distorts the band structure and changes the effective mass. At the Dirac points, fermions are massless, but a change in energy from the Fermi level leads to the appearance of mass. Estimating the average effective mass over the Brillouin zone yields a value of 1/18 of the electron mass $m_e$ [29]. This estimate is obtained by comparing the conductivity with the conductivity calculated using the Drude formula. An external field changes the energy and mass of quasiparticles. The current arising due to tunneling, caused by the conductivity of graphene, leads to a voltage drop along the carrier trajectories if the field was applied sufficiently far from the gap. This may reduce the tunneling current, which for tunneling devices is closed through the power source. Electrons can be supplied to the graphene sheet through contact with a metal, and if the tunneling current is small and the longitudinal length of the graphene sheet is short, the specified voltage drop can be neglected. Electrons in graphene are quasiparticles. Obviously, the simplest approach to estimating the tunneling current consists in ignoring the internal dynamics and using the standard dispersion $\boldsymbol{\varepsilon}\left(k_x, k_y\right)$, on the basis of which it is possible to construct the wave functions of quasi-particle electrons approaching the edge of graphene and reflecting from it. The band structure is constructed using the vectors $\boldsymbol{\tau}_1 = a\left(0, 1/\sqrt{3}\right)$, $\boldsymbol{\tau}_2 = a\left(-1, -1/\sqrt{3}\right)/2$, $\boldsymbol{\tau}_3 = a\left(1, -1/\sqrt{3}\right)/2$, where $a = \sqrt{3}a_0 = 0.246$ nm, $a_0 = 0.142$, nm, $\gamma_0 = 2.8$ eV, $\gamma_0' \sim 0.1$ eV. For it, we have [29–37]

$$\boldsymbol{\varepsilon}^{\pm}(k_x, k_y) = \pm\gamma_0 \left| \sum_{l=1}^{3} -i\mathbf{k}\cdot\boldsymbol{\tau}_l \right|. \tag{16}$$

Energy (16) corresponds to the case of electron-hole symmetry (lower and upper signs) and can also be written as [29–38] $\boldsymbol{\varepsilon}^{\pm}(k_x, k_y) = \pm\gamma_0\sqrt{3 + f(\mathbf{k})} = \pm\gamma_0 w(\mathbf{k})$, where the functions are denoted

$$f(\mathbf{k}) = 2\cos\left(\sqrt{3}k_y a\right) + 4\cos\left(\sqrt{3}k_y \frac{a}{2}\right)\cos\left(3k_x \frac{a}{2}\right),$$

$$w(\mathbf{k}) = \sqrt{1 + 4\cos(3k_x a/2)\cos\left(\sqrt{3}k_y a/2\right) + 4\cos^2\left(\sqrt{3}k_y a/2\right)},$$

relating as $w^2(\mathbf{k}) = 3 + f(\mathbf{k})$. For the finite integral of the overlap, we can write

$$\mathrm{E}^{\pm}(\mathbf{k}) = \frac{\boldsymbol{\varepsilon}^{\pm}(\mathbf{k})}{1 \pm \gamma_0' f(\mathbf{k})/\boldsymbol{\varepsilon}^{\pm}(\mathbf{k})} = \boldsymbol{\varepsilon}^{\pm}(\mathbf{k}) \mp \gamma_0' f(\mathbf{k}). \tag{17}$$

Next, we consider the symmetric case $\mathrm{E}^{\pm}(\mathbf{k}) = \boldsymbol{\varepsilon}^{\pm}(\mathbf{k})$. Let us consider the Schrödinger equation in the effective mass approximation [38]

$$\left(\hbar^2 m_{jl}^{-1}(\mathbf{k})\partial_j\partial_l + 2\mathrm{E}(\mathbf{k})\right)\psi_{\mathbf{k}}(\mathbf{r}) = 0. \tag{18}$$

Here, summation is performed over the repeated indices. In this approximation, the quasiparticle moves in the conduction band and in the valence band as a free particle, but the effective mass is a tensor and depends on the wave vector. This reflects the interaction with the periodic lattice of atoms. We define the energy as $\mathrm{E}(\mathbf{k}) = \mathrm{E}_0 + \boldsymbol{\varepsilon}^{\pm}(\mathbf{k})$, where the upper sign corresponds to the conduction band, and the lower one to the valence band. Further, we will use different reference levels $\mathrm{E}_0$, which will be specified in the text. In reality, particles in graphene obey the Schrödinger equation with a periodic potential [33–37]

$$\left(\frac{\hbar^2\nabla_{xy}}{2m_e} + V(\mathbf{r}) - \mathrm{E}\right)\psi(\mathbf{r}) = 0, \tag{19}$$

in which $\psi(\mathbf{r}) = \psi_A(\mathbf{r})\chi_A(\mathbf{k}, r) + \psi_B(\mathbf{r})\chi_B(\mathbf{k}, r)$, $V(\mathbf{r})$ is the periodic potential. In the **kp**-approximation, when the quasi-pulse is located in the vicinity of Dirac points, the equation in the effective mass approximation [33–37] is derived from SE (19) by decomposition in a small parameter

$$-i\hbar v_F \begin{pmatrix} 0 & \partial_x - i\partial_y \\ \partial_x + i\partial_y & 0 \end{pmatrix} \begin{pmatrix} \psi_A(\mathbf{r}) \\ \psi_B(\mathbf{r}) \end{pmatrix} = \mathrm{E} \begin{pmatrix} \psi_A(\mathbf{r}) \\ \psi_B(\mathbf{r}) \end{pmatrix}. \tag{20}$$

It is written in the form $\left(v_F\left(\hat{\sigma}_x p_x + \hat{\sigma}_y p_y\right) - \mathrm{E}\right)\psi(\mathbf{r})$. It contains the Pauli matrices. This equation reduces to the Dirac equation for massless fermion particles. It is valid for small momenta, i.e., in the vicinity of Dirac points, and, in essence, is an equation in the effective mass approximation, which in this case is equal to zero. For equation (20), Klein’s paradox was predicted in graphene [39], which consists in the transmission of a rectangular barrier without reflection at normal incidence and some other angles. In work [34], the transmission coefficient $D^+(\phi) = |T(\phi)|^2$ is given as a function of the angle of incidence of a quasiparticle for tunneling through a rectangular potential barrier of thickness $d$ and height $V_0$ In the form

$$D^+(\phi) = \frac{\cos^2(\theta)\cos^2(\phi)}{\left[\cos(dq_x)\cos(\theta)\cos(\phi)\right]^2 + \sin^2(dq_x)\left[1 - ss'\sin(\theta)\sin(\phi)\right]^2}. \tag{21}$$

In this formula $\phi = \arctan(k_y / k_x)$, $\theta = \arctan(k_y / q_x)$, $k_y = k_F \sin(\phi)$, $s = \mathrm{sgn}(\mathrm{E})$, $s' = \mathrm{sgn}(\mathrm{E} - V_0)$, $\mathrm{E} = v_F \hbar |\mathbf{k}|$, outside the barrier $k_x = k_F \cos(\phi)$, $k_y = k_F \sin(\phi)$, and inside the barrier $q_x = \sqrt{\left(\hbar^{-1} V_0 / v_F - k\right)^2 - k_y^2}$, $k_F = \mathrm{E}_F / (\hbar v_F)$. When deriving (21), the wave function, taking into account chirality in the vicinity of two Dirac points, was represented as a bispinor [34], so (19) was obtained by stitching only the wave functions in graphene on the left, right, and under the barrier, but without stitching their derivatives. In the barrier region, graphene was described by the same Dirac equation. A potential barrier can be created by placing a graphene sheet in the gap between two plane-parallel electrodes: a cathode and an anode (with such a gap cut across it), and applying a voltage $U_a = \mp V_0 / e$ to the anode. This potential will increase linearly in the gap between the cathode and the anode, and will be constant in the anode gap, i.e., the profile will be trapezoidal. A grounded electrode must also be introduced behind the anode, and then a rectangular profile will be obtained as a limit when the distances between the electrodes tend to zero (i.e., a very sharp change in potential is required to create a rectangular profile). When deriving (21), a smooth change in potential was assumed. By changing the sign of the potential, both a barrier and a well can be created, and the barrier for electrons is a well for holes. Evanescent waves were not considered when deriving (21). According to (21), the barrier is completely transparent under normal incidence and may also be transparent at certain other angles. Obviously, the barrier is equally transparent both from left to right and from right to left. It should be noted that in pure graphene at zero temperature, the single-electron density of states per unit cell at the Fermi level is zero, and the graph of its dependence on energy is presented in Fig. 3 (see [34–37]).

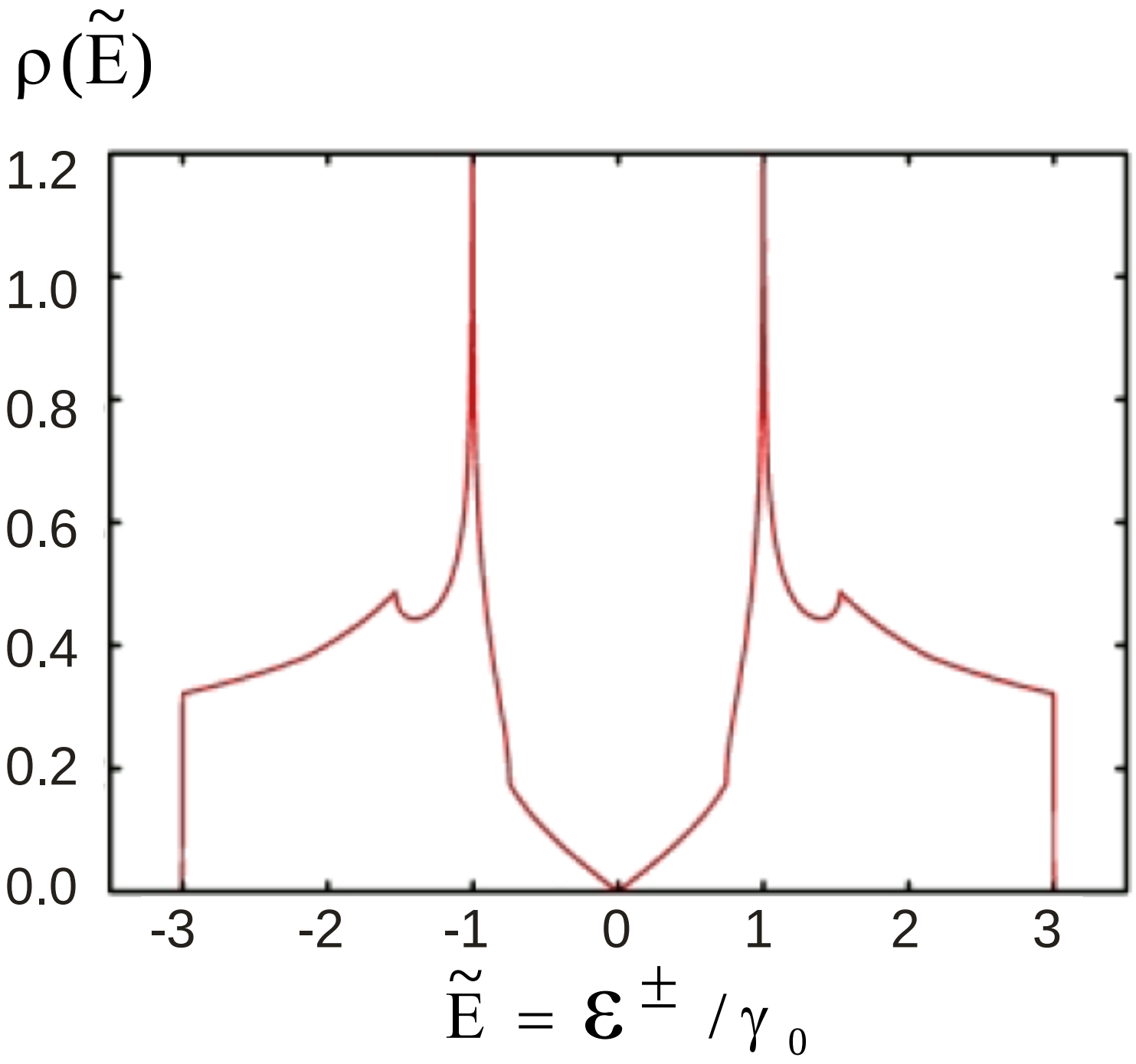

Fig. 3. Density of states in graphene per unit cell as a function of the normalized energy $\tilde{E} = \boldsymbol{\varepsilon}^{\pm}(\mathbf{k})/\gamma_0$ at $\gamma'_0 = 0$

It is obtained by calculating the spectral integral over the Brillouin zone, taking into account the finite lifetime $\tau = 1/\omega_c$ of quasiparticles (excitations):

$$\rho_0(\omega\hbar) = -\frac{2\,\mathrm{Im}}{4\pi^2} \int_{BZ} \sum_{l=\pm} \frac{dk_x dk_y}{\hbar\omega - \boldsymbol{\varepsilon}^l(k_x, k_y) + i\hbar\omega_c}.$$

Let us find the local density of states in *k*-space. We have [40–42]

$$G(k_x) = \frac{g_s}{(2\pi/a)^2} \int_{BZ} dk_x dk_y = \frac{4g_s}{(2\pi/a)^2} \int_0^{k_x} dk'_x \int_0^{4\pi/(3\sqrt{3}a) - k_x/\sqrt{3}} dk'_y = \frac{4g_s k_x (4\pi/(3a) - k_x/2)}{(2\pi/a)^2 \sqrt{3}},$$

or $G(k_x) = (\pi^{-2} 3^{-1/2}/6) k_x a (8\pi - 3k_x a)$. Here, we took the value $g_s = 2$, quadrupled the result, and moved on to the integral over a quarter of the zone. Full density is $G(K_x) = 2/(3\sqrt{3})$. Since the edge length of the zone’s hexagon is $4\pi(/3\sqrt{3}a)$, and the total area of the zone is $8\pi^2/(3\sqrt{3}a^2)$, then, taking into account the area per state $(2\pi/a)^2$ and the factor $g_s = 2$, we get the same result for $G(K_x)$. Local density equals

$$g(k_x) = (d/dk_x) G(k_x) = \frac{4g_s (4\pi/(3a) - k_x)}{(2\pi/a)^2 \sqrt{3}}.$$

Our next task is to replace the integration over energy with integration over $k_x$. To do this, we need to express $k_y$ in terms of $k_x$ and energy. By approximating $\rho$ based on the graph in Fig. 3, we can write

$$g(k_x) = \int\limits_0^{\mathrm{E}} \rho(\tilde{\mathrm{E}}) d\tilde{\mathrm{E}} . \tag{22}$$

In (22), the energy is measured from the bottom of the valence band. The linear approximation makes it possible to calculate the integral and express the energy as the root of a quadratic equation explicitly in terms of $g(k_x)$, i.e., to obtain the function $\mathrm{E} = \Phi(k_x)$. It should be noted that the density of states for epitaxial graphene can differ significantly, but minima occur in the vicinity of the Fermi level, although narrow peaks may also be present. This behavior justifies considering tunneling taking into account the entire Brillouin zone with the introduction of the quasiparticle mass.

Let us define the components of the inverse effective mass tensor for electrons and holes as $\hat{m}_{jl}^{-1} = \hbar^{-2} \partial_{k_j} \partial_{k_l} \boldsymbol{\mathcal{E}}^{\pm}(k_x, k_y)$ [43], where $j,l=x,y$. The upper sign refers to holes, and the lower sign refers to electrons. Obviously, the tensors are the same for electrons and holes and have the same components

$$m_{xx}^{-1}(\mathbf{k}) = \frac{9\gamma_0 a^2}{\hbar^2 w^3(\mathbf{k})} \cos\left(\sqrt{3}k_y b\right) \left( \cos\left(\sqrt{3}k_y b\right) \sin^2(3k_x b) + \frac{w^2(\mathbf{k})}{2} \cos(3k_x b) \right),$$

$$m_{xy}^{-1}(\mathbf{k}) = \frac{3\sqrt{3}\gamma_0 a^2}{2\hbar^2 w^3(\mathbf{k})} \sin(3k_x b) \left( \sin\left(2\sqrt{3}k_y b\right) \left[ 2\cos\left(\sqrt{3}k_y b\right) + \cos(3k_x b) \right] - w^2(\mathbf{k}) \sin\left(\sqrt{3}k_y b\right) \right), \tag{23}$$

$$m_{yy}^{-1}(\mathbf{k}) = \frac{3a^2\gamma_0}{\hbar^2 w^3(\mathbf{k})} \left\{ \sin^2\left(\sqrt{3}k_y b\right) \left[ 2\cos\left(\sqrt{3}k_y b\right) + \cos(3k_x b) \right]^2 + w^2(\mathbf{k}) \left( \cos\left(2\sqrt{3}k_y b\right) + \cos\left(\sqrt{3}k_y b\right) \cos(3k_x b)/2 \right) \right\}.$$

Here $b = a/2$. In the center of the Brillouin zone $f(0) = 6$, $w(0) = 3$, and we have a parabolic dispersion law $m_{xx}^{-1}(0) = m_{yy}^{-1}(0) = 3\gamma_0 a^2 / (2\hbar^2)$, $m_{xy}^{-1}(0) = 0$ [29], with an effective mass $m_{eff} = 0.29 m_e$. In the vicinity of Dirac points $f(\mathbf{K}) = f(\mathbf{K}') = -3$, $w(\mathbf{K}^{(\prime)}) = 0$, the inverse tensors have a singularity, and the effective mass becomes zero. Let us find the dependence of the mass on the wave vector in the vicinity of the Dirac point $\mathbf{K} = 2\pi\left(1, 1/\sqrt{3}\right)/(3a)$. To do this, we take $\mathbf{k} = \mathbf{K} + \Delta\mathbf{k}$ and expand in terms of a small parameter $\Delta\mathbf{k}$. Taking into account three terms in the cosine expansion, we have

$$w(\mathbf{K}+\Delta\mathbf{k}) \approx \sqrt{\frac{9a^2}{4}\left(\Delta k_x^2+\Delta k_y^2\right)+\frac{a^2}{8}\Delta k_y^2+\frac{15a^3}{16}\Delta k_y^3-\frac{27a^4}{32}\Delta k_x^2\Delta k_y^2+\frac{3a^5}{32}\Delta k_y^4}\,.$$

With the notation $|\Delta\mathbf{k}|=\sqrt{\Delta k_x^2+\Delta k_y^2}$ and with the last two terms omitted under the square root, this quantity can be written in the form

$$\begin{array}{c} w(\mathbf{K}+\Delta\mathbf{k}) \approx \dfrac{3a}{2}|\Delta\mathbf{k}|\sqrt{\left[1+\dfrac{\Delta k_y^2}{18|\Delta\mathbf{k}|^2}+\dfrac{5a\Delta k_y^3}{12|\Delta\mathbf{k}|^2}-\dfrac{a^2\Delta k_x^2\Delta k_y^2}{36|\Delta\mathbf{k}|^2}+\dfrac{a^3\Delta k_y^4}{24|\Delta\mathbf{k}|^2}\right]} \approx \\ \approx \dfrac{3a}{2}|\Delta\mathbf{k}|\left(1-\dfrac{\Delta k_y^2}{36|\Delta\mathbf{k}|^2}+\dfrac{5a\Delta k_y^3}{24|\Delta\mathbf{k}|^2}\right) \end{array}.$$

Given that the round bracket is close to one, we write $w(\mathbf{K}+\Delta\mathbf{k})\approx 3a|\Delta\mathbf{k}|/2$, $\mathcal{E}(\mathbf{K}+\Delta\mathbf{k})=\hbar v_F|\Delta\mathbf{k}|$, where $v_F=3a\gamma_0/(2\hbar)=1.57\cdot 10^6$ m/s. We also have expansions

$$m_{xx}^{-1}(\mathbf{K}+\Delta\mathbf{k})\approx\frac{9\gamma_0a^2}{2\hbar^2w^3(\mathbf{k})}\left(\frac{9a^2\Delta k_x^2}{8}-\frac{w^2(\mathbf{k})}{2}\right)\approx-\frac{3\gamma_0a\Delta k_y^2}{2\hbar^2|\Delta\mathbf{k}|^3},$$

$$m_{yy}^{-1}(\mathbf{K}+\Delta\mathbf{k})\approx\frac{9a^2\gamma_0}{4\hbar^2w^3(\mathbf{K}+\Delta\mathbf{k})}\left[\frac{3a^2\Delta k_y^2}{2}+\frac{3a^3\Delta k_y\left(\Delta k_y^2-3\Delta k_x^2\right)}{4}-w^2(\mathbf{k})\right],$$

$$m_{xy}^{-1}(\mathbf{K}+\Delta\mathbf{k})\approx\frac{27\gamma_0a^2}{8\hbar^2w^3(\mathbf{K}+\Delta\mathbf{k})}\left(\frac{3a^2\Delta k_x\Delta k_y}{2}-3\frac{a^3\Delta k_x\left(3\Delta k_x^2-\Delta k_y^2\right)}{8}+a\Delta k_xw^2(\mathbf{k})\right).$$

Directly from the calculations, it is clear that $m_{xy}^{-1}(\mathbf{K})=0$. The singularity of the tensor (21) at the Dirac points indicates zero mass. However, the dependence $m_{xx}^{-1}(\mathbf{k})$ and $m_{yy}^{-1}(\mathbf{k})$ on the mass varies when approaching the singular points along different trajectories.

The wave function must take into account the density of states and the dependence of the mass on **k**, i.e., it must represent a wave packet in **k**. It is convenient to express it in terms of the component $k_x$. We construct the specified function in the valence band for electrons in the form of $\psi_{\mathbf{k}}^{\pm}(x,y)=\exp(\pm ik_xx)\exp(ik_yy)$,

$$\psi^{\pm}(x,y)=\int\limits_{BZ}A_{\pm}(\mathbf{k})\psi_{\mathbf{k}}^{\pm}(x,y)dk_xdk_y\,. \tag{24}$$

In (24), the integration is carried out over the Brillouin zone. In this case, the vector must lie on the energy surface. We are interested in electrons approaching the edge, and we need their density per unit length, which depends on $k_x$. Therefore, we take the positive values $k_x$ along the Brillouin zone $0 \le k_x \le 2\pi/(3a)$ and the “+” sign in (24). By sewing (matching) the wave function and its derivatives at the edges of the electrodes, we obtain the reflection coefficient $R(k_x, k_y)$ and the transmission coefficient $T(k_x, k_y)$, as well as the barrier transparency $D^+(k_x, k_y) = |T(k_x, k_y)|^2$.

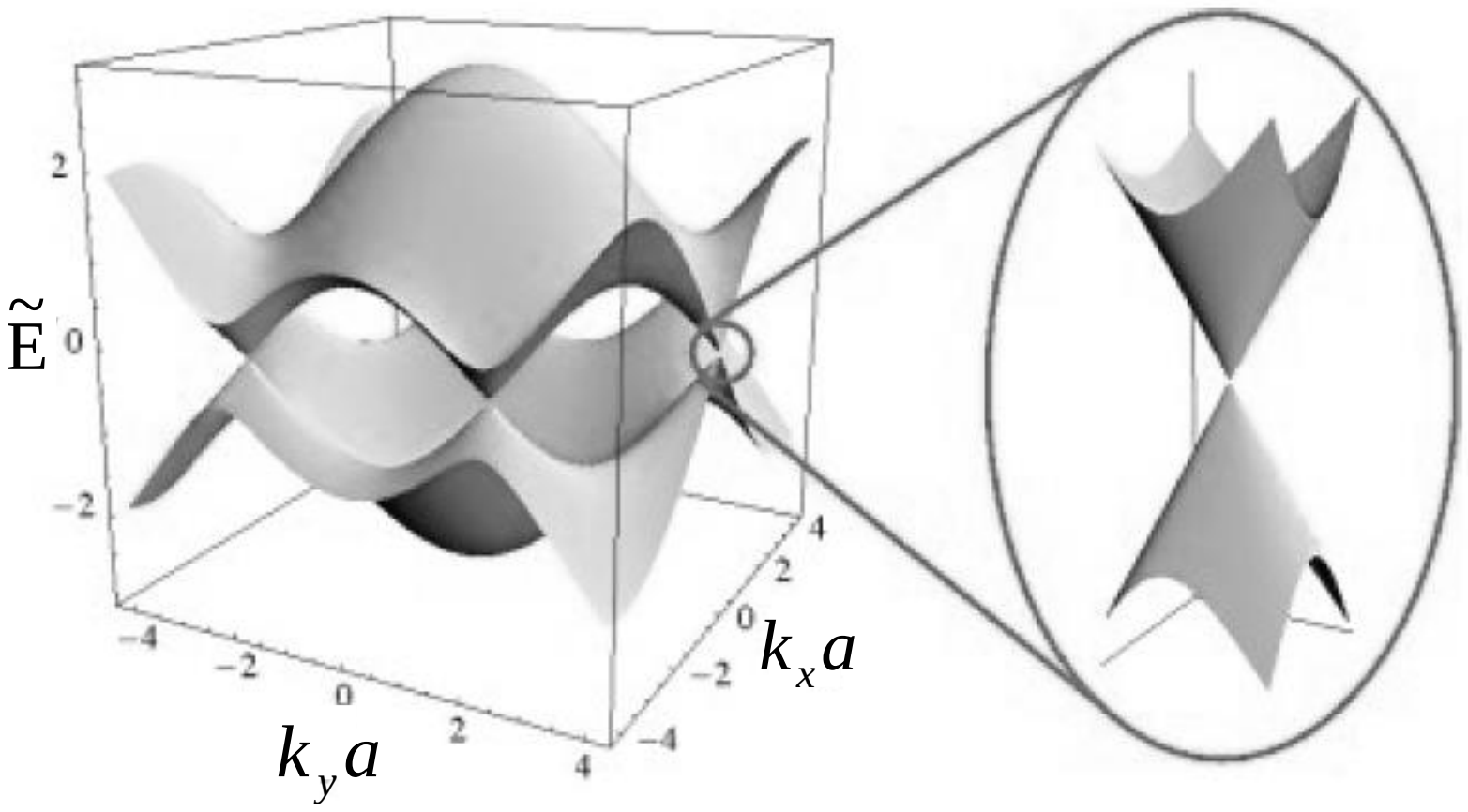

Fig. 4. Band structure of graphene. The dispersion of charge carriers at the Dirac point is shown at an enlarged scale

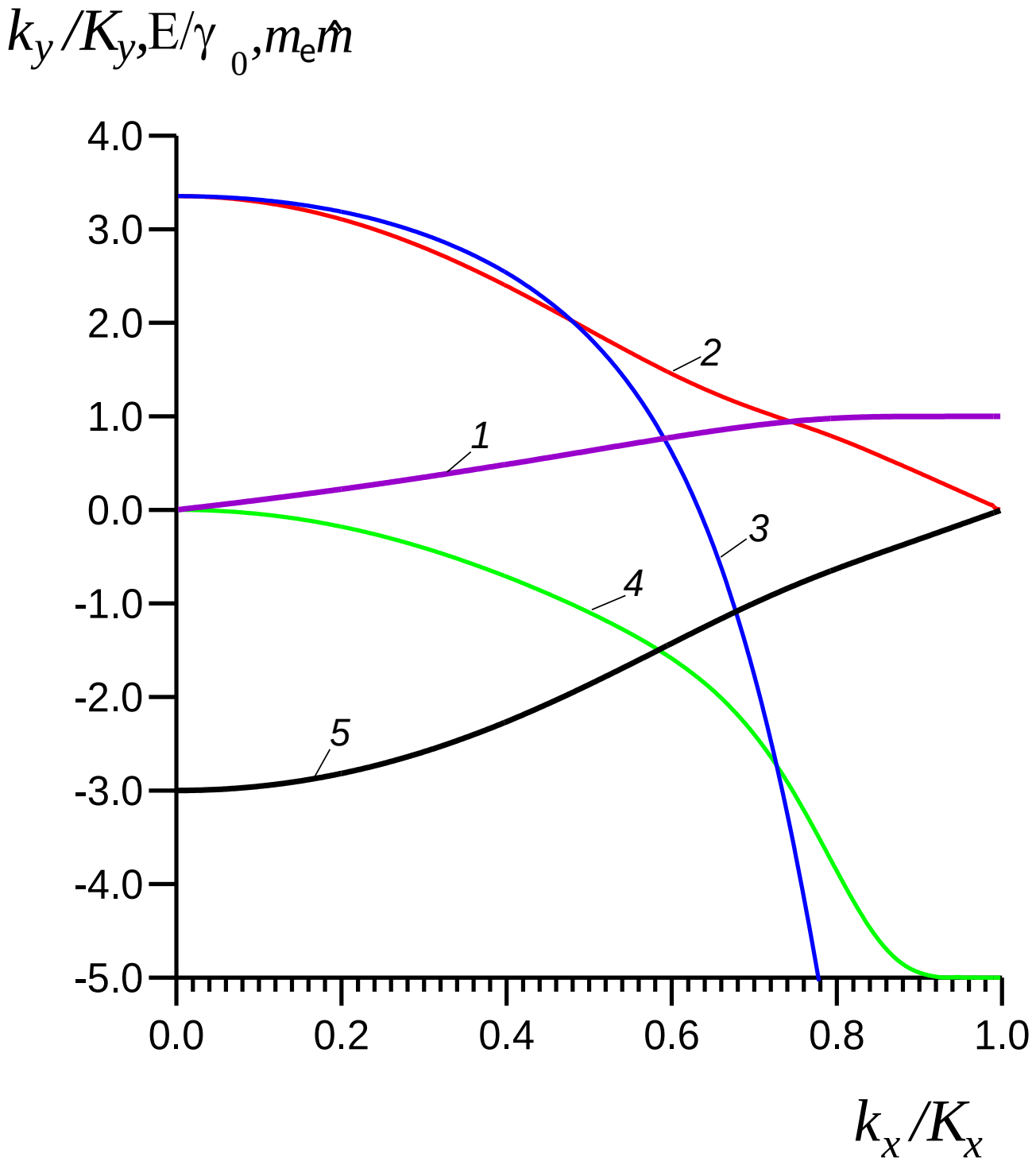

Fig. 5. Dependence $k_y / K_y$ (curve 1), $m_e m_{xx}^{-1}$ (curve 2), $m_e m_{yy}^{-1}$ (curve 3), $m_e m_{xy}^{-1}$ (curve 4), $E / \gamma_0$ (curve 5) on $k_x / K_x$

Let us solve the problem using the Schrödinger equation (18) in order to obtain a second equation in addition to (16), so as to express all variables in terms of $k_x$. Substituting the wave function into the Schrödinger equation, we obtain the relation

$$m_{xx}^{-1}(\mathbf{k})k_x^2 + m_{yy}^{-1}(\mathbf{k})k_y^2 + 2m_{xy}^{-1}(\mathbf{k})k_x k_y = 2\mathrm{E}(\mathbf{k})/\hbar^2. \tag{25}$$

It follows from this that not all wave vectors belonging to the surface in Fig. 4 can be used, but only those that satisfy it. At the center of the zone, the right-hand side of (25) must become zero, so $\mathrm{E}(\mathbf{k}) = 3\gamma_0 + \mathcal{E}^-(\mathbf{k}) = 3\gamma_0 - \gamma_0 w(\mathbf{k})$. Further, we will use this particular definition of energy, and we will approximate the density of states on the left half of the graph in Fig. 3 for such energy values. Equation (25) is transcendental with respect to $k_y$. Our goal is to obtain the function $k_y = \kappa(k_x, \mathrm{E})$, considering the variables to be independent, and to take into account the contribution to tunneling when moving at all angles relative to the cut. We consider the waves in both directions to be independent, i.e. $|A_+(\mathbf{k})| = |A_-(\mathbf{k})| = A(\mathbf{k})$. We rewrite equation (25) in the form

$$k_y = k_x \frac{-m_{xy}^{-1}(\mathbf{k}) \pm \sqrt{\left(m_{xy}^{-1}(\mathbf{k})\right)^2 + 2m_{xx}^{-1}(\mathbf{k})\mathrm{E}(\mathbf{k})/(k_x\hbar)^2}}{2m_{yy}^{-1}(\mathbf{k})}. \tag{26}$$

Only real solutions (26) should be used. However, the components of the inverse mass tensor can be negative, see Fig. 5, and the roots of equation (26) can be complex, which makes no sense. The reason is that the Schrödinger equation (18) in the effective mass approximation is indeed approximate and is applicable only in the vicinity of the parabolicity point, not throughout the entire zone. At this point, it should be $\partial \mathrm{E}/\partial k_x = \partial \mathrm{E}/\partial k_y = 0$. In our case, this is the point $\mathbf{k} = 0$. Dirac points are also such points, but there the expansion has a different form and is meaningful only in their vicinity. Accordingly, in (25) one should set $\mathbf{k} = 0$, and consider the modulus $k$ to be small. The presence of two points $\mathbf{K}$ and $\mathbf{K}'$ makes it possible to introduce the quantum number $s$ and the bispinor. Since the free Dirac equation is nothing other than an expression of the energy operator in terms of the momentum operator, at an arbitrary point one should expand the energy in a series in $\mathbf{k}$ and obtain expansions of the type

$$\mathrm{E}(\mathbf{k} + \Delta\mathbf{k}) = \mathrm{E}(\mathbf{k}) + (\partial/\partial k_x)\mathrm{E}(\mathbf{k})\Delta k_x + (\partial/\partial k_y)\mathrm{E}(\mathbf{k})\Delta k_y + (\partial/\partial k_x)^2 \mathrm{E}(\mathbf{k})\Delta k_x/2 + \ldots. \tag{27}$$

This leads to complex wave equations that also contain first derivatives. For the dependence $\mathrm{E}(\mathbf{K} + \Delta\mathbf{k}) \approx 3\gamma_0 a\sqrt{\Delta k_x^2 + \Delta k_y^2}/2$, when the energy is measured from the Fermi level, the zero-order term is absent, and in the linear approximation (with an accuracy of $\mathbf{\Delta k}^2$), we obtain the dispersion relation $\mathrm{E}(\mathbf{K} + \Delta\mathbf{k}) \approx \hbar v_F |\mathbf{\Delta k}|$. In the general case, when considering the second order of smallness, another vector $\boldsymbol{\mu}^{-1}(\mathbf{k}) = (\hbar k)^{-1} \nabla_{\mathbf{k}} \mathrm{E}(\mathbf{k})$ should be also introduced, and then the wave equation in the effective mass approximation, corresponding to the expansion up to the second order in (27), should take the form $\left(i\hbar\partial_t + i\hbar k \boldsymbol{\mu}^{-1}(\mathbf{k}) \cdot \nabla + (1/2)\hbar^2 m_{jl}^{-1}(\mathbf{k}) \partial_j \partial_l\right) \psi_{\mathbf{k}}(\mathbf{r}) = 0$. In it, energy is counted from $\mathrm{E}(\mathbf{k})$ and can take both positive and negative values, while the vector $\boldsymbol{\mu}^{-1}$ has a dimensionality inversely proportional to mass, with $\mu_x \mu_x^{-1} + \mu_y \mu_y^{-1} = 1$. It should be noted that the given wave equation, like equations (18) and (20), is not relativistically covariant; it simply reflects the dispersion law obtained from the solution of the standard Schrödinger equation with a periodic potential. In this sense, it is no different from the Schrödinger equation for a free particle, which reflects the dispersion law $\mathrm{E} = \mathbf{p}^2 / (2m_e)$. The only difference is that this law contains one term, i.e., it is exact. The negative components of the mass tensor $\hat{m}$ mean that the quasiparticle moves against the action of the corresponding field component. This is also equivalent to the fact that the electron behaves like a hole. Thus, the effective mass approximation is suitable for calculating the barrier transmission for a quasiparticle at any point **k**, but the wave equation, in addition to the tensor $\hat{m}^{-1}$, contains the vector $\boldsymbol{\mu}^{-1}(\mathbf{k})$ and first derivatives, and may also contain higher-order derivatives with corresponding quantities determined from the expansion of the energy in a Taylor series in the vicinity of this point. Approximation (18) can work when the gradient $\nabla_{\mathbf{k}} \mathrm{E}$ is small. For graphene, this is a fairly extensive region in the center of the Brillouin zone. Nevertheless, using relations of the type (26) to calculate the tunneling current is problematic.

We will use a more constructive approach by expressing $k_y$ from (14) in the form of

$$k_y = \kappa(k_x, \mathrm{E}) = \frac{2}{\sqrt{3}a} \arccos\left( \frac{-\cos(3k_x a/2) + \sqrt{\cos^2(3k_x a/2) + w^2(\mathbf{k}) - 1}}{2} \right). \tag{28}$$

При возведении $w$ в квадрат число корней удваивается, поэтому в (28) взят один знак корня. Действительно, при $k_x = 0$, $w$=3 получаем правильный результат $k_y = 0$, в точке **K** имеем $w$=0, и соответственно $k_y = 2\pi / (3\sqrt{3}a)$. В точке $(0, 4\pi / (3\sqrt{3}a))$ опять $w$=0 и $k_y = 4\pi / (3\sqrt{3}a)$. В формуле (28) положим $\mathrm{E} = 3\gamma_0 - \gamma_0 w$ , поэтому она определяет функцию $k_y = \kappa(k_x, \mathrm{E}) = \kappa(k_x, \Phi(k_x))$, что далее пишем как $k_y = \tilde{\kappa}(k_x)$. При этом энергия отсчитывается от центра зоны. Если считать $k_x$ и $\mathrm{E}$ независимыми величинами, то $d\mathrm{E} = \left[(\partial/\partial k_x)\mathrm{E}(k_x, \tilde{\kappa}(k_x)) + \tilde{\kappa}'(k_x)(\partial/\partial k_y)\mathrm{E}(k_x, \tilde{\kappa}(k_x))\right]dk_x$. С другой стороны $d\mathrm{E} = \Phi'(k_x)dk_x$. Учитывая, что $\tilde{\kappa}'(k_x) = (\partial/\partial k_x)\kappa(k_x, \Phi(k_x)) + \Phi'(k_x)(\partial/\partial\Phi)\kappa(k_x, \Phi(k_x))$, можно получить выражение для $\Phi'(k_x)$, из которого интегрированием определяется энергия. Производные вычисляются достаточно просто, например,

$$\frac{\partial\kappa}{\partial\Phi} = \frac{2w/\gamma_0}{\sqrt{3}a\sqrt{4 - \left(-\cos(3k_x a/2) + \sqrt{\cos^2(3k_x a/2) + w^2 - 1}\right)^2}\sqrt{\cos^2(3k_x a/2) + w^2 - 1}},$$

however, in this formula, when determining $\Phi'(k_x)$, for energy it is already necessary to use an approximation based on equation (20). The formula for the energy $\Phi'(k_x)$ is quite lengthy, so we do not present it here. Thus, the dispersion equation (14) in the form (28), together with (22), allows us to express E and $k_y$ through $k_x$. Figure 5 shows the dependencies of $\mathrm{E} = \Phi(k_x)$, $k_x = \kappa(k_x)$, as well as the normalized tensor components $m_e\hat{m}^{-1}(k_x)$.

When calculating the current density, we assume that the value $2A^2(\mathbf{k})$ at $\mathbf{k}$ lying on the dispersion surface in Fig. 4 determines the probability density of all particles in the Brillouin zone with a given value $k^2 = k_x^2 + k_y^2$ (or with the corresponding energy value), i.e., we take $2A^2(\mathbf{k}) = \rho(\mathrm{E}(\mathbf{k}))$. Here, we have taken into account the possibility of wave propagation in both directions $\pm y$. It should be noted that in problems of many-particle tunneling, the particle flux (or the probability flux) is considered [44]). When the wave flow (24) hits the barrier, it is partially reflected; the flow density remains continuous, and a wave function appears in front of the barrier

$$\psi_{\mathbf{k}}(x, y) = A(\mathbf{k})\left[\exp(ik_x x) + R\exp(-ik_x x)\right]\exp(ik_y y). \tag{29}$$

Function (29) corresponds to a particle from the flux falling on the barrier at an angle, i.e., moving along $x$ and $y$, taking into account the probability of its reflection. Let us represent the wave packet as an integral over $k_x$ and adhere to the following calculation method. First, let us move on to integrating over energy. The density of particles per unit length per second impinging on the edge, with velocity $v_x(\mathrm{E})$ and energy E, is $dn = \rho(\mathrm{E})v_x(\mathrm{E})(2S)^{-1}d\mathrm{E}$. Here $S = a^2\sqrt{3}/2 = 0.051$ $nm^2$ is the area of the graphene unit cell. Some of them tunnel, and the tunnel current density can be written as

$$J^+ = \frac{e}{2S} \int_0^{3\gamma_0} D^+(\mathrm{E}) v_x(\mathrm{E}) \rho(\mathrm{E}) d\mathrm{E}. \tag{30}$$

Here $D^+(\mathrm{E})$ is the barrier transparency coefficient, and $v_x = k_x \hbar m_{xx}^{-1}$ is the quasiparticle velocity. Formula (30) is inconvenient because it requires expressing the components of **k** in terms of energy. Writing down the function $\rho(\mathrm{E}) = \rho(\mathrm{E}(k_x, \kappa(k_x, \mathrm{E}))) = \rho(\mathrm{E}(k_x, \kappa(k_x, \Phi(k_x)))) \equiv \rho(k_x)$, and similarly identifying $D^+(k_x, \tilde{\kappa}(k_x)) \equiv D^+(k_x)$, $m_{xx}^{-1}(k_x, \tilde{\kappa}(k_x)) \equiv m_{xx}^{-1}(k_x)$, we obtain

$$J^+ = \frac{e\hbar}{\sqrt{3}a^2} \int_0^{2\pi/(3a)} D^+(k_x) m_{xx}^{-1}(k_x) \rho(k_x) \Phi'(k_x) k_x dk_x. \tag{31}$$

Let us present another form for the current density. Using the local density in momentum space, we obtain a simpler expression

$$J^+ = \frac{e\hbar}{\sqrt{3}a^2} \int_0^{2\pi/(3a)} D^+(k_x) g(k_x) m_{xx}^{-1}(k_x) k_x dk_x. \tag{32}$$

It makes $g(k_x)$ sense as $\rho(k_x)\Phi'(k_x) = \rho(k_x) d\mathrm{E}/dk_x$.

In the gap, the electron is described by the usual Schrödinger equation. For it, the kinetic energy is determined from the expression $\mathrm{E}_k = \left[p_x^2 + \hbar^2 \kappa^2(k_x)\right]/(2m_e) = \mathrm{E} - V(x)$, so the component of the wave vector has the form

$$\tilde{k}_x(k_x, V) = \hbar^{-1} p_x = \hbar^{-1} \sqrt{2m_e \left(\tilde{\mathrm{E}}(k_x) - V(x)\right)}. \tag{33}$$

Expression (33) has a standard form. In it $\tilde{\mathrm{E}}(k_x) = 3\gamma_0 - \gamma_0 w(k_x) - \hbar^2 \kappa^2(k_x)/(2m_e)$, and $\tilde{k}_x$ corresponds to the motion of the electron in the gap, i.e., to the waves $a^{\pm}(x) \exp(\pm i \tilde{k}_x x)$. The negative addition to the energy associated with the transverse motion worsens the tunneling. Since the function $V(x)$ is negative, in the barrier region $\tilde{\mathrm{E}}(k_x) < V(x)$ the value $\tilde{k}_x$ is imaginary, while in the well region $\tilde{\mathrm{E}}(k_x) > V(x)$ it is real.

## 7. CALCULATION OF TUNNEL CURRENT IN GRAPHENE

We solve the SE using the transfer matrix method, approximating the potential in a discrete number of points by a step function $V_n = V(x_n)$ with samples taken at the centers of the steps. We take the same intervals $\Delta x_l = \Delta x$, with the exception of the grid electrode, which we describe by one step, since the potential does not change there. The segment matrix has the form

$$\hat{T}_l(k_x) = \begin{bmatrix} \cos(k_l \Delta x_l) & -i k_l^{-1} \sin(k_l \Delta x_l) \\ -i k_l \sin(k_l \Delta x_l) & \cos(k_l \Delta x_l) \end{bmatrix}. \tag{34}$$

In it $k_l = \tilde{k}_x(k_x, V_l)$. For the overbarrier regions, the values $k_l$ are real, and for the underbarrier regions, they are imaginary. The solution program for the SE consists of constructing the complete transmission matrix $\hat{T} = \hat{T}_1 \hat{T}_2 ... \hat{T}_N$ by multiplying the region matrices and calculating the transmission coefficient from the system of two equations $1 + R = (T_{11} - iT_{12}/k)T$ and $1 - R = ik_0(T_{21} - iT_{22}/k)T$. By adding these equations, we obtain the result $T = 2/[T_{11} + T_{22}(k_0/k) + i(k_0 T_{21} - T_{12}/k)]$ and $R = 1 - k_0(T_{21} - iT_{22}/k)T$. Since also $Z = (1 + R)/(1 - R) = (kT_{11} - iT_{12})/(ik_0 kT_{21} + k_0 T_{22})$, the reflection coefficient from the barrier can be found in another way: $R = (Z - 1)/(Z + 1)$, with $|R|^2 + |T|^2 = 1$. The calculated transparency (tunneling) coefficient of the barrier $D^+(k_x) = |T(k_x)|^2$ depends on $k_x$. Accordingly, we carry out calculations for all discrete values $k_x$, based on which we determine the integral (32). The momentum of the electrons at the anode increases due to acceleration during over-barrier motion. The flux of quasiparticles incident per unit length on the section is determined by the value $v_x \rho(k_x)/(2S)$, while the transmitted flux is determined by the amplitude $v_x \rho(k_x)(2S)^{-1} |T(k_x)|^2$. When an electron hits the drain (anode), it leads to the relaxation of the additional momentum acquired due to the field, approximately over the mean free path, and to the heating of the electrode. The values $D^+(k_x) = |T(k_x)|^2$ for small $k_x$ are exponentially small for the barriers in Fig. 1, but for barriers with a well, RT is possible. For the structures under consideration, this occurs when the gate potential is greater than the drain potential. The influence of quasiparticles with small values $k_x$ can be enhanced for a gate in the form of several parallel graphene strips, which leads to a potential with several wells and humps.

The function $\rho$ can be found numerically based on model approaches of the DFT with the tight banding method, or calculated using a complete elliptic integral via an approximate formula, for example, as given in [34]. For our calculations, we approximated the results shown in Fig. 3 with broken lines. It is sufficient to use a linear approximation consisting of four broken lines. You can even use two broken lines; in this case, the region with a narrow peak above the 0.6 level (Van Hove singularity) can be completely excluded if there is no RT for the corresponding energy. The graph in Fig. 3 is practically indistinguishable from the one presented in works [34, 35]. When using (31), this approximation is not necessary, but it should be used to obtain the relationship (22). In the formulas given, we have taken the dependence $v_x = m_{xx}^{-1}\hbar k_x$. For non-parabolic dispersion, this is an approximation, and away from the band center it works inaccurately. For the dependence $k_y = \tilde{\kappa}(k_x)$, the value $m_{xy}^{-1}$ is negative, and near the Fermi level $m_{yy}^{-1}$ is also negative, see Fig. 5. The components $\mu_x^{-1} = -3a\gamma_0 \left(k\hbar w(\mathbf{k})\right)^{-1} \sin(3k_x a/2)\cos\left(\sqrt{3}k_y a/2\right)$ and $\mu_y^{-1} = -\sqrt{3}a\gamma_0 \left(k\hbar w(\mathbf{k})\right)^{-1} \sin\left(\sqrt{3}k_y a/2\right)\left[\cos(3k_x a/2) + 2\cos\left(\sqrt{3}k_y a/2\right)\right]$ are also negative. At the band center, these components are small. By defining the velocity component in terms of $p_x$ and energy, we find

$$v_x(k_x) = \frac{\sqrt{2\mathrm{E} - \hbar^2 \tilde{\kappa}^2(k_x) m_{yy}^{-1} - 2\hbar^2 k_x \tilde{\kappa}(k_x) m_{xy}^{-1} - 2\hbar^2 k k_x \mu_x^{-1} - 2\hbar^2 k \tilde{\kappa}(k_x) \mu_y^{-1}}}{\sqrt{m_{xx}^2 m_{xx}^{-1}}}. \tag{35}$$

This is a more precise expression, and it yields a slightly better result for (28). In the center of the zone, we get $v_x = m_{xx}^{-1}\hbar k_x$.

In numerical integration, for all points of the quadrature formulas, we first calculate $D^+(k_x)$. When using (35) on the boundary, we need to eliminate indeterminacies of the type 0/0. For example, the value $m_{xx}^{-1}$ depends on the trajectory of approach to the singular point. For the trajectory $k_y = \tilde{\kappa}(k_x)$ shown in Fig. 5 $\Delta k_y << \Delta k_x$, and this value tends to zero. Indeed, if we set $k_y = K_y$, we get $m_{xx}^{-1}(k_x) = 9\gamma_0 a^2 \sqrt{1 + \cos(3k_x a/2)} / \left(2^{7/2}\hbar^2\right)$. When approaching along a perpendicular trajectory $k_x = K_x$, and we have a singularity

$$m_{xx}^{-1}(k_y) = -\frac{9\gamma_0 a^2 \cos\left(\sqrt{3}k_y b\right)}{2\hbar^2 \left[1 - 2\cos\left(\sqrt{3}k_y a/2\right)\right]}.$$

The simplest way to calculate the integral is to exclude a small neighborhood of the point $K_x$.

## 8. 2DEG METAL MODEL ON A SUBSTRATE

As another task, consider a 2DEG in the form of a well-conducting thin metallic or semiconductor layer (film), for example, of the *n*-InSb type, on a dielectric substrate. The layer thickness is several nanometers, and the gaps are on the order of tens of nanometers, which allows us to consider the conducting structure as a 2DEG. Since the layer contains many atoms in the transverse direction, the work function can be considered the same as for a bulk conductor. In this case, the model allows us to consider the carriers as an electron Fermi gas with an electron mass $m_e$, the levels of which are located from the bottom of the conduction band to the Fermi level $V_F < 0$. The specified interval is equal to the Fermi energy $E_F$, which for metals and semimetals can take values from 1.53 (Cs) to 14.6 (Be). We assume the carriers to be free, and the dispersion to be quadratic. Given that the work functions are on the order of $W \sim 4 \pm 2$ eV, the bottom of the conduction band can have a depth of up to 10–18 eV. If a potential of the order of 20 V is applied to the gate, then in the formed potential well, at a certain width, levels will arise through which low-energy electrons from almost the entire band can resonantly tunnel. It is only important to create a structure with a sufficient number of such levels, which requires a wide and deep well. Here, the case of a multi-well potential is of interest. To obtain an expression for the current density of the type (28), it is necessary to calculate the density of electrons approaching the barrier in the range of kinetic energies $\mathrm{E}_k = p_x^2 / (2m_e)$ and $\mathrm{E}_k + d\mathrm{E}_k$. It is convenient to measure kinetic energy from the bottom of the conduction band, i.e., to consider it positive. The specified density is given, for example, in [22,44]. Using it and taking into account the two-dimensionality, we find

$$J^+ = \frac{e m_e t_0}{2\pi^2 \hbar^3} \int_0^{\mathrm{E}_F} D^+(\mathrm{E})(\mathrm{E}_F - \mathrm{E}) d\mathrm{E}. \tag{36}$$

In this formula, the thickness of the 2DEG layer is denoted by $t_0$, and the transparency coefficient is calculated for the barrier at energies within the region $-\mathrm{E}_F - W < \mathrm{E} < -W$. It indicates that a strong tunneling current can be achieved by using materials with a high carrier concentration (high Fermi energy); in this case, a low work function is important, as well as the presence of regions with high barrier transparency. Since the transparency coefficient is usually exponentially small, the latter factor is more important than a low work function. Formula (34) is approximate in the sense that the number of states for it is proportional to an integer number of de Broglie wavelengths that fit within the size $t_0$ [37]. For thicknesses of several nm or less, this number should be determined by solving the quantum problem for the corresponding film structure.

At RT, complete transparency can occur in several regions and at energies significantly below the Fermi level. It should be noted that, even for formula (36), the density of electrons impinging on the barrier at the Fermi level is zero, and the contribution to the current in its small vicinity is small. For room temperature, the results can be adjusted by raising the Fermi level by a certain amount in $k_B T \sim 0.026$ eV. Compared to a metal film, a 2DEG in graphene has the advantage that its average effective mass is small, and its dispersion is not parabolic, which, given approximately the same surface carrier density, leads to a higher tunneling current.

## 9. DISCUSSION OF THE RESULTS AND CONCLUSIONS

Graphene transistor structures are highly promising for nanoelectronics [45]. The numerical results in the form of a dependence of transparency on the normalized value $k_x/K_x$ for a triode graphene structure are presented in Fig. 6, and for the dependence $D^+$ on the normalized kinetic energy $\mathrm{E}_k/\mathrm{E}_F$ for a copper film with a thickness of 5 nm on a substrate with a dielectric constant $\varepsilon=5.6$ — in Figs. 7 and 8. Figure 9 shows the grid current–voltage characteristic of a graphene transistor. The first gap results in a higher barrier, so it is significantly smaller than the second one to ensure the RT.

401 steps were used to solve the US, and 900 points were taken when calculating integrals (30) and (34). In the diode structure, the coefficient $D^+$ increases monotonously with the anode voltage, but is exponentially small. 6, and the maximum transparency for graphene is observed for quasi-particles with energies in the region of the peak density of states $\rho$. Complete RT does not appear in the triode metal film structure. In a tetrode structure, it manifests itself at sufficiently small gaps (about 1 nm, Fig. 7, curve 7). The frequency of peak recurrence increases with the size of the grid electrode $t_g$, so to obtain a large current, the gap must be small and the size of $t_g$ large.

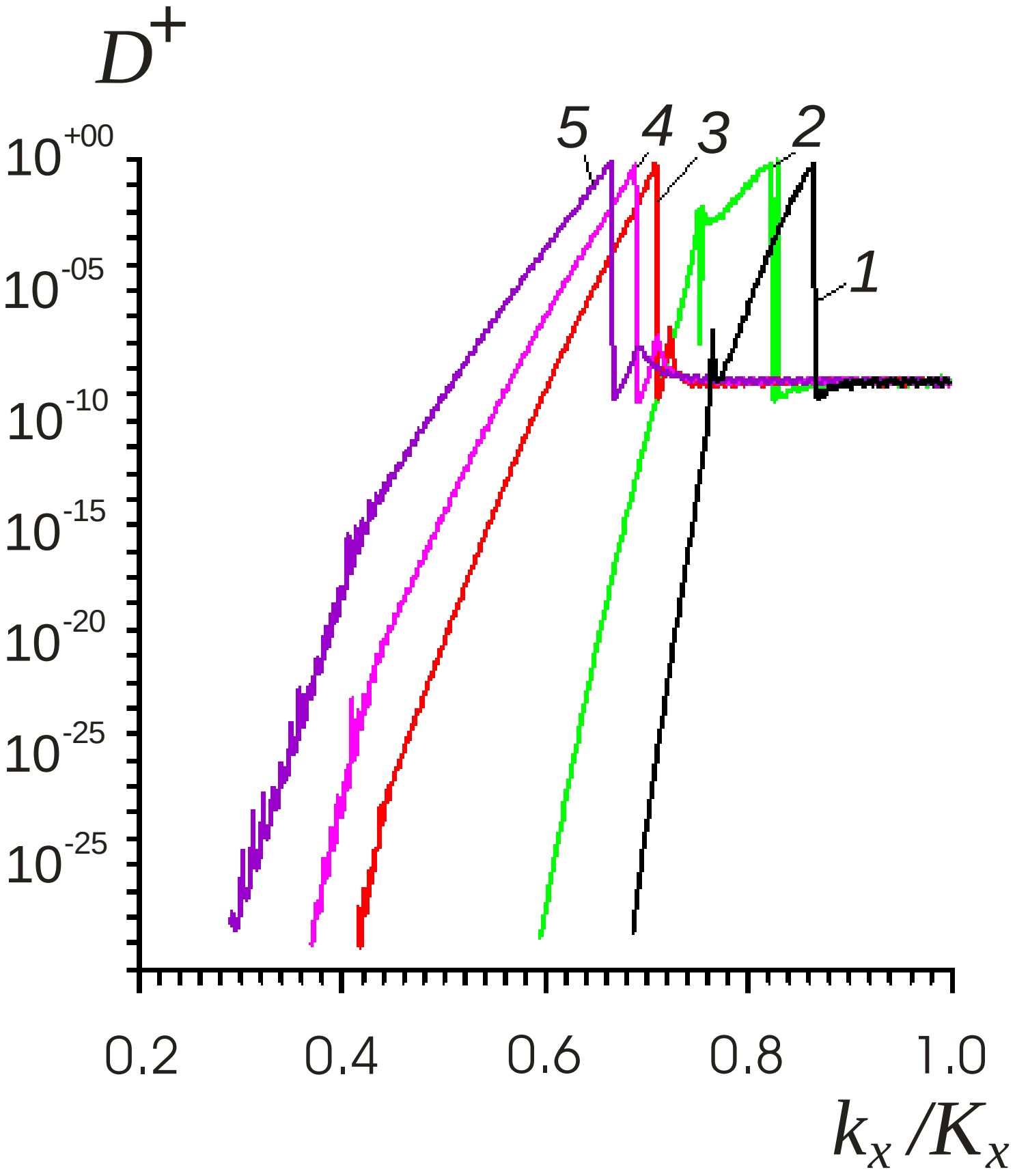

Fig. 6. Transmission coefficient $D^+$ depending on $k_x/K_x$ for the graphene triode at different voltages (V) on the grid: 3 (curve 1), 5 (2), 10 (3), 12 (4), 15 (5) and $U_a$=5. Triode structure: $s_1 = s_2 = 5$ nm, $t = 15$ nm, $\varepsilon = 3$

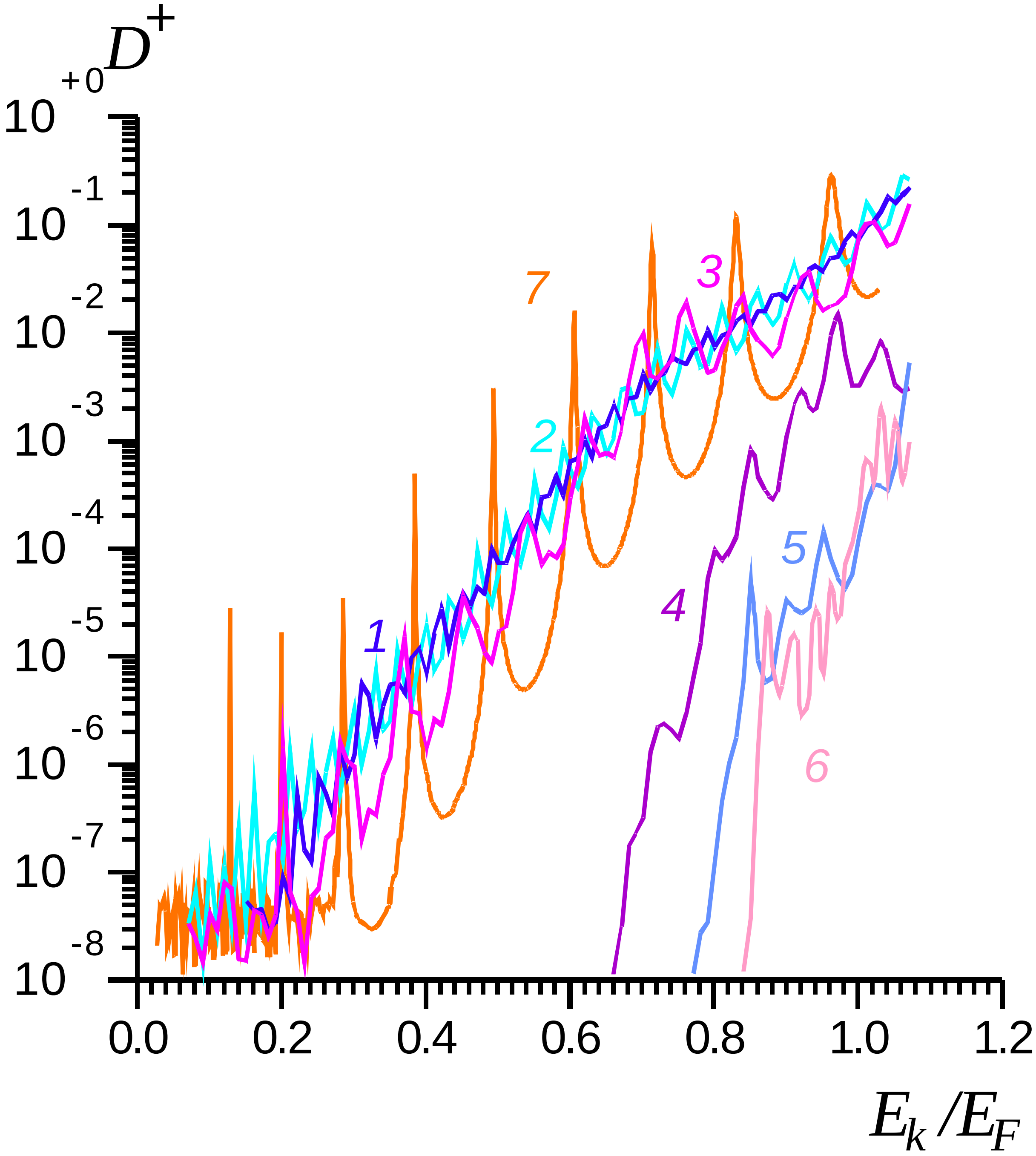

Fig. 7. Transparency $D^+$ of a triode made of a copper film with a thickness of 5 nm on a substrate with $\varepsilon=5.6$, depending on $E_k/E_F$ for different gap and grid sizes (in nm) (curves 1–6), and a tetrode with zero potential on the second grid. Taken: $2s1=1$ (curves 1–3, 7); $2s1=2$ (4); $2s1=3$ (5, 6); $U_a=U_g=7$ eV (curves 1–3, 6, 7); $U_a=7$, $U_g=20$ (4, 5). Everywhere, $E_F=7$ eV, $W=4.5$ eV. For the triode: $2s2=10$, grid size $t_g=10$

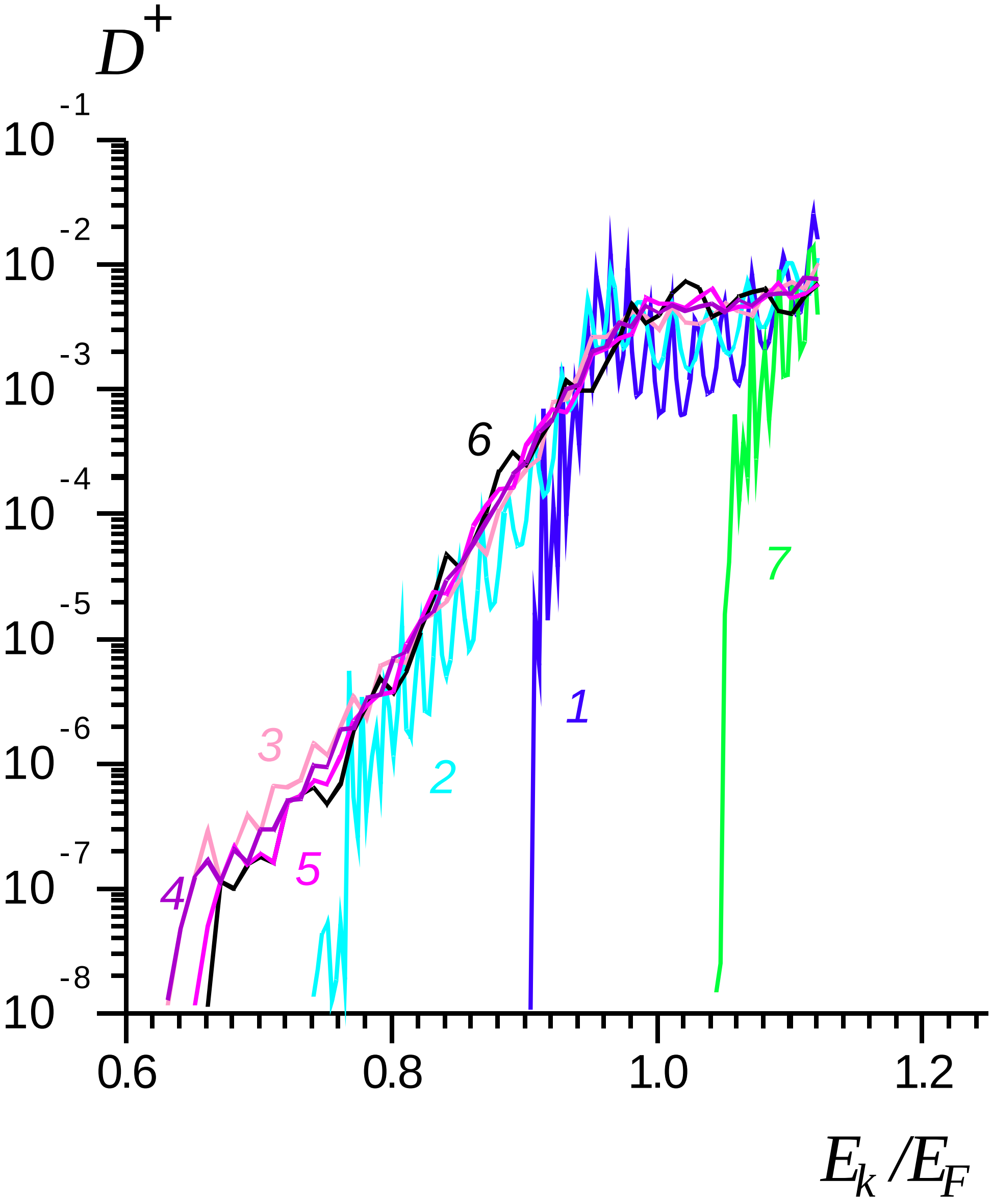

Рис. 8. Transparency $D^+$ of the copper film triode Thickness of 5 nm on the substrate $\varepsilon$=5.6 depending on normalized kinetic energy $E_k/E_F$ at different gate voltage $U_g$ (V): 1 (curve 1), 2 (2), 3 (3), 6 (4), 8 (5), 10 (6), 0 (7). $E_F$=7 eV, $U_a$=7 V, $W$=4.5 eV, $2s1$=1, $2s2$=10 (nm)

Triode graphene structures can exhibit broad peaks $J^+$ with falling sections and can be used in active devices. It should be noted that the graphene structure produces approximately three orders of magnitude more current than a copper 2DEG film with a thickness of 4 nm. For graphene, the density of $\pi$-electrons is $n_S = 3.9 \cdot 10^{19}$ $m^{-2}$. For copper, the volumetric density of conduction electrons is $n_V = 8.6 \cdot 10^{28}$ $m^{-3}$. Taking into account the lattice constant of copper, $3.615 \cdot 10^{-10}$ m, we obtain the surface concentration of electrons per one layer of atoms $n_S = 3.1 \cdot 10^{19}$, which is approximately consistent with that of graphene. A copper film with a thickness of 8 atomic layers produces a tunnel current that is approximately 4 orders of magnitude smaller than that of graphene, which can be explained by the order of magnitude smaller average effective mass and the greater influence of transverse motion. Transverse motion in a metal with quadratic dispersion leads to a low density of electrons approaching the barrier with a given kinetic energy, which is very small in the vicinity of the Fermi level and equal to zero at the level. Since the barrier is most transparent precisely for such energies, while for low energies the transparency is exponentially small, this explains the given conclusion. It should be noted that the conductivity of graphene at room temperature, due to the high mobility of Dirac electrons, can be comparable to the conductivity of a 10-nm-thick copper film (28 atomic layers), since the conductivity is mainly due to quasiparticles in the vicinity of the Fermi level.

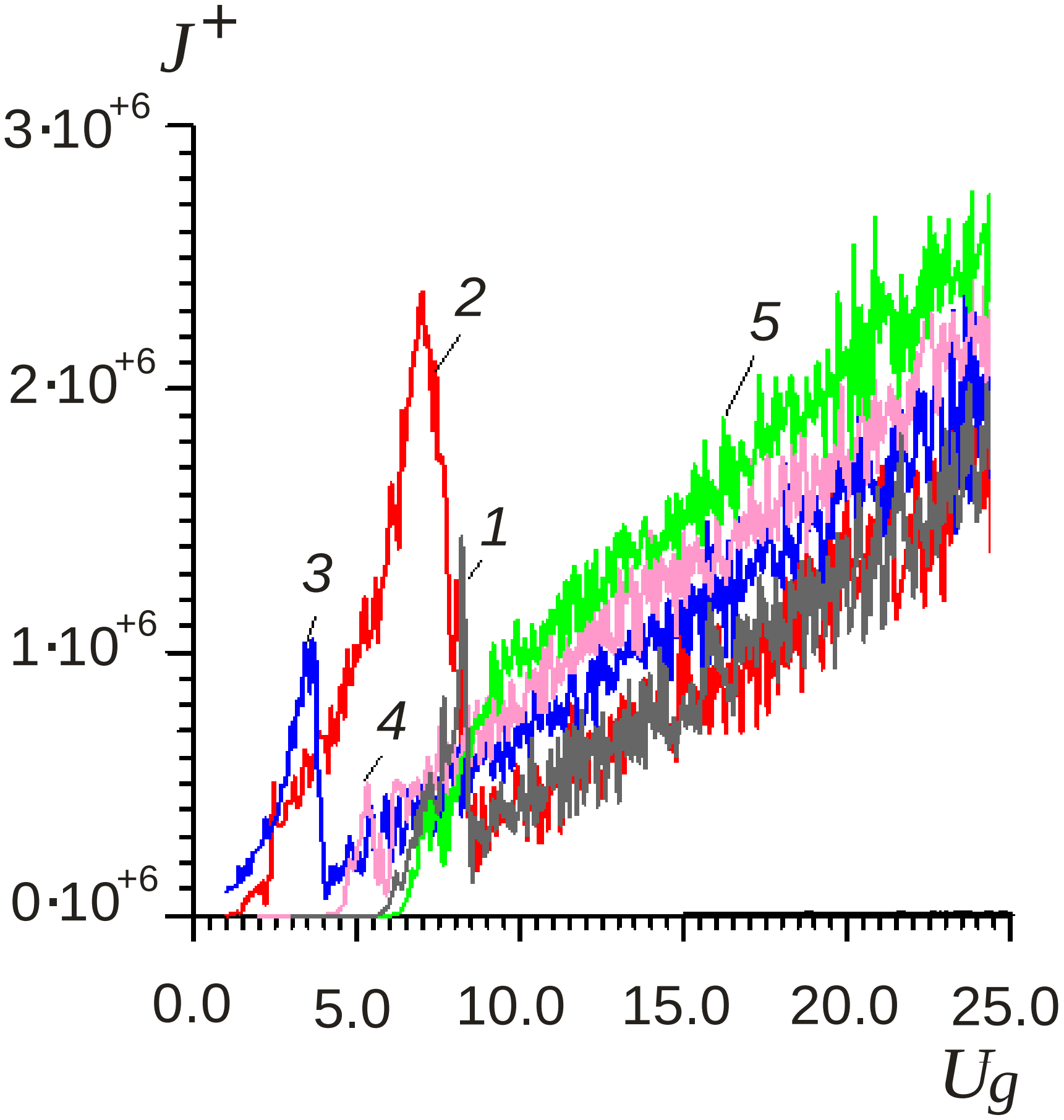

Fig. 9. Linear current density $J^+$ as a function of voltage $U_g$ for a graphene triode with a configuration $2s_1 = 2s_2 = 10$, $t = 15$ (nm) on a substrate with a dielectric constant of $\varepsilon$=3 (curves 3, 4), $\varepsilon$=6 (curve 5), and without it (curves 1–3) at different voltages $U_a$ (V): 3 (curves 1, 3); 5 (2.5); 8 (4)

We examined the smooth edges of the cut. In reality, the atomic structure leads to a jagged edge at the atomic scale. The approach considered allows us to analyze 2DEG structures in which the edge is formed, for example, in the form of a zigzag pattern at the nanometer scale. The potential distribution in this case can be obtained as a solution to the integral equation with a more complex boundary. In such a potential, tunneling will no longer be one-dimensional, which requires the development of appropriate methods for solving the Schrödinger equation. The current should then be defined as a certain average value over the characteristic size of the edge. An increase in the field strength near the tips and an increase in the total length of the irregular cut will lead to an increase in the integral current, which can formally be described as a reduction in the effective work function for a smooth edge.

The use of graphene structures for tunneling appears to be promising. The presented numerical results for graphene correspond to a zigzag-type edge (without taking into account the actual atomic edge), since the corresponding Brillouin zone has been considered. In [17], the work functions and the $V(x)$ distribution for a graphene sheet with an edge were calculated depending on the edge type. The results were obtained using the Vienna Ab initio simulation package (VASP), which is based on the DFT method. The zigzag edge with an OH bond had the lowest work function of 1.76 eV, whereas the edge with an OH bond had the highest work function of 1.74 eV. The barrier profiles in this work also depend on the type of edge and the atoms on it. Some of the presented curves are very close to curve 1, Fig. 1. Another part of the curves in [17] differs in that there are small peaks at small distances from the edge. They are caused by the influence of the edge atoms. The average work function was approximately 5.7 eV, with a spread of about 2 eV. It can be concluded that the results obtained using the DFT method are in good agreement with the electrostatic approach to calculating the potential that was used in this work.

Depending on a number of factors, the local density of states may differ from Fig. 3. In this case, the appearance of Dirac electrons with a high density will lead to a sharp change in the tunneling current. When calculating the tunneling current of real structures, the density of states should either be modeled or approximations of the known corresponding results should be used. In solid-state resonant tunneling diodes and transistors, the movement of charge carriers occurs in crystalline structures. In planar structures, movement may occur in air. At voltages of the order of several tens of volts, ionization effects of air molecules may become noticeable, which disrupts the operation of the devices. Since the mean free path at normal pressure for low-energy electrons is about 1 μm, this effect is insignificant for nanoscale structures, and using a vacuum is not advisable.

To increase the current, extended quasi-periodic structures that form multi-well potentials can be used. For such structures, the mean free path is important, taking into account the movement in the electrodes and in the air. Here, using a vacuum and low temperatures makes it possible to avoid the aforementioned ionization effects. For high-current vacuum THz electronics, devices with four electrodes are promising: a pulling quasi-periodic grid, with a constant high potential, is used to create a high-current beam, while the grid located behind it and between the anode serves to control the current. Such electron sources can be used in the development of THz-range TWT. The considered planar structures can be connected in parallel, increasing the output power or currents.

**Funding.** The work was supported by the Ministry of Education and Science of the Russian Federation (state assignment FSR-2026-0006).